\documentclass[aps,prl,twocolumn,superscriptaddress]{revtex4-2}

\usepackage{amsmath,amssymb,bm}
\usepackage{mathtools}
\usepackage{graphicx}
\usepackage{xcolor}
\usepackage{hyperref}

\usepackage[normalem]{ulem}
\usepackage{color, soul}

\begin{document}

\title{Minimizing Entropy Production at Fixed Transport Current via Force
Geometry}

\author{Erez Aghion} \affiliation{Department of Physics, University of Louisiana
at Lafayette, Lafayette, LA 70504, USA} \email{erez.aghion@louisiana.edu}
\author{Swetamber Das} \affiliation{Department of Physics, School of Engineering
and Sciences, SRM University-AP, Amaravati, Mangalagiri 522240, Andhra Pradesh,
India} \email{swetamber.p@srmap.edu.in}

\begin{abstract}
We identify a force-geometric mechanism for minimizing the entropy production
rate at fixed particle current in overdamped stochastic dynamics.
The net force driving the probability current combines external and
information-theoretic forces, whose variances and covariance define a two-force
geometry. An exact separation of the entropy production rate into
mean-transport and fluctuation contributions makes fixed current optimization
equivalent to minimizing the net force variance. This equivalence holds
without assuming linear response, slow driving, or a steady state. At
nonequilibrium steady state, we prove a correlation--variance theorem: for
finite, nonzero force variances, their ratio fixes the force correlation
coefficient. The fluctuation cost then vanishes precisely at perfect
anticorrelation. In two prototypical examples: a 1D tilted biharmonic ratchet and a
2D periodically driven nonreciprocal linear system, tuning this
geometry lowers the entropy production rate at fixed current even when
individual force fluctuations remain large.
\end{abstract}

\maketitle

\textit{Introduction.}--- Minimizing entropy production at fixed particle
transport current for overdamped  systems is a fundamental thermodynamic
inverse-design
problem~\cite{Prigogine1967,Leighton2022,%
VanVuSaito2023ThermodynamicUnification}.  This optimization is central to
functional
performance in driven
colloids~
\cite{BlickleBechinger2012RealizationMicrometreSizedStochasticHeatEngine,%
Demirors2017,YangBevan2020},
Brownian ratchets~\cite{Reimann2002BrownianMotors,Spiechowicz2014,
Schwemmer2018,SpiechowiczLuczka2024}, and molecular
machines~
\cite{JulicherAjdariProst1997ModelingMolecularMotors,Derenyi1999,LiToyabe2020},
where directed transport must be sustained at minimal energetic cost. Existing
approaches
including thermodynamic geometry and optimal transport theory are primarily
formulated for
finite-time transformations between given statistical states, with the
thermodynamic
cost encoded geometrically in control-parameter space or through the Wasserstein
distance in probability space%
~\cite{Sivak2012ThermodynamicMetrics,Aurell2011OptimalProtocols, Zulkowski2015,
Zhong2024BeyondLinearResponse}.  Thermodynamic uncertainty
relations~\cite{BaratoSeifert2015,Gingrich2016Dissipation,%
horowitz2020thermodynamic,VoVuHasegawa2022}, speed
limits~\cite{Shiraishi2018,DieballGodec2024}, and entropic current
bounds~\cite{DechantSasa2018CurrentFluctuations,DechantSasa2018,%
Dechant2022MinimumEntropyProduction} provide general constraints relating
dissipation either to currents and their fluctuations or to dynamical speed. Yet
none provides a direct physical principle for identifying the
minimum-dissipation operating state while maintaining a prescribed transport
current---a gap we address in this paper.

The entropy production rate (EPR) quantifies irreversibility and, in an
isothermal nonequilibrium steady state (NESS), is directly proportional to the
heat dissipation rate~\cite{glansdorff1971thermodynamic}.
Because the probability current and thermodynamic force form a conjugate
flux--force
pair~\cite{Sekimoto1998Langevin,Li2019QuantifyingDissipation}, the EPR can
equivalently be written as a
quadratic form of the net thermodynamic force, the sum of the external
(deterministic) and
information-theoretic forces~\cite{FrishRon2020,aghion_das_2026}.  This reveals
an exact mean--fluctuation
decomposition: one contribution is governed by the mean net force, and hence by
the transport current, while the other is set by the fluctuations of the net
force about its mean.  Within overdamped Markovian dynamics with constant
isotropic mobility and diffusion, this decomposition holds at all times and in
arbitrary dimensions, without assuming linear response or stationarity.

\begin{figure}[h!]
\centering
\includegraphics[width=\columnwidth]{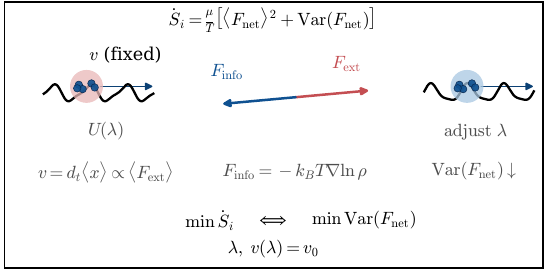}
\caption{Force-geometric optimization at fixed mean transport, $v(t):=d_t\langle
x\rangle_t$. The landscape parameters $U(\lambda)$ are tuned to sustain a finite
$v(t)$ while minimizing the net force variance $\operatorname{Var}(F_{\rm
net})_t$, Eq.~\eqref{eq:two-force-fixed-transport-optimization}. Tuning
$\lambda$ toward perfect anticorrelation between $F_{\rm ext}$ and $F_{\rm
info}$ reduces geometric waste, thereby slowing the EPR at fixed current,
Eq.~\eqref{eq:epr-transport-variance}.}
\label{fig:force-geometry-schematic}
\end{figure}

We formulate the optimization directly at the level of the instantaneous EPR: at
a given transport current, the mean-force contribution is fixed, leaving net
force
fluctuations as the only reducible thermodynamic cost
(Fig.~\ref{fig:force-geometry-schematic}).  Minimizing entropy
production is therefore exactly equivalent to minimizing the net force variance.
Resolving this variance into contributions from the external and
information-theoretic force sectors
turns the problem into a geometric one: the residual cost is governed by
both force variances and their mutual covariance, with negative covariance
suppressing net force fluctuations rather than requiring the minimization of
either sector individually.

At NESS, this geometry is constrained by an exact
correlation--variance relation: the force correlation coefficient is determined
by the
ratio of fluctuation magnitudes of the two forces and remains
non-positive.  Under this variance locking, matching the two force
fluctuations enforces perfect anticorrelation, making it the unique
condition under which the magnitude of the covariance equals each individual
force
variance. At this point of perfect cancellation, the net force fluctuation
vanishes identically even when the external and information-theoretic forces
individually can remain strongly fluctuating.

We next describe the two-force geometry for the external force $\bm F_{\rm ext}$
and
 information-theoretic force $\bm F_{\rm info}$, and formulate the constrained
optimization problem.
 We then apply the framework to two experimentally relevant transport settings:
directed Brownian
 motion in a structured periodic potential landscape and periodically driven
dynamics with tunable nonreciprocal coupling.

\textit{Two-force geometry of overdamped dynamics.} --- Consider an overdamped
system evolving in a $d$-dimensional physical space and described by
the Langevin equation: $\dot{\bm x} = \mu \bm F_{\rm ext}(\bm x,t) +
\sqrt{2D}\,\bm\eta(t)$, with constant scalar mobility $\mu$ and constant
isotropic diffusion coefficient $D=\mu k_B T$. The components of $\bm\eta(t)$
are independent standard Gaussian white noises. We work in the laboratory
frame, which is the preferred frame of the thermal bath.
 The probability current is $\bm J=\mu\rho\,\bm F_{\rm net}$,
with $\bm F_{\rm net} = \bm F_{\rm ext}+\bm F_{\rm info}$, $\bm F_{\rm info} =
-k_B T\nabla\ln\rho(\bm x,t)$, where $\rho(\bm x,t)$ represents
the instantaneous probability density. Here and below, angle brackets
$\langle\cdot\rangle_t$ denote spatial averages over $\rho(\bm x,t)$ at time
$t$. We assume periodic
boundary conditions or sufficient decay at infinity, for which
$\langle\bm F_{\rm info}\rangle_t=0$.
Both $\bm F_{\rm ext}$ and $\bm F_{\rm info}$ are distinct force sectors
contributing to $\bm F_{\rm net}$.
 The variance of $\bm F_{\rm info}$ is proportional to the Fisher information
$\mathcal I[\rho(t)]=\int d\bm x\,\rho|\bm\nabla\ln\rho|^2$:
$\operatorname{Var} (\bm F_{\rm info})_t =
(k_BT)^2\mathcal{I}[\rho(t)]$~\cite{Nicholson2020TimeInformation}.  This force
is an entropic restoring force generated by spatial variations in the
probability density, so it locally opposes probability gradients and, together
with the external force, governs relaxation toward equilibrium in the absence
of nonequilibrium driving. Under nonequilibrium
forcing, $\bm F_{\rm info}$ competes with $\bm F_{\rm ext}$, and their balance
controls the instantaneous probability structure and entropy production.

For isotropic overdamped diffusion, the internal EPR is the second moment of the
net
force and decomposes into mean and variance:
\begin{align}
 \dot S_i(t)&=
\frac{\mu}{T}\left\langle |\bm F_{\rm net}|^{2}\right\rangle_t
=\frac{\mu}{T}\left [\left|\langle\bm F_{\rm net}\rangle_t\right|^{2} +
\operatorname{Var}(\bm F_{\rm net})_t\right] \nonumber
\label{eq:epr-mean-variance},
\end{align}
 where $\operatorname{Var}(\bm F_{\rm
net})_t = \left\langle |\bm F_{\rm net}|^{2}\right\rangle_t - \left|\langle\bm
F_{\rm net}\rangle_t\right|^{2}$.  The first contribution is determined entirely
by the mean net force, whereas the second measures the thermodynamic cost
associated with spatial fluctuations of the net force about its mean.

The mean net force has a direct transport interpretation.  For overdamped
Langevin dynamics, the mean transport current or mean drift velocity is given
by~\cite{Reimann2002BrownianMotors} $\bm v(t) := d_t
\left\langle{\bm x}\right\rangle_t = \left \langle{\dot{\bm x}}\right\rangle_t$,
which under the stated boundary conditions, is subsequently $=\mu\langle\bm
F_{\rm net}\rangle_t =
\mu\langle\bm F_{\rm ext}\rangle_t$
(see Supplemental Material~\ref{sec:SM-mean-current}). We then use $\bm v$ to
rewrite the EPR expression as follows:
\begin{equation}
 \dot S_i(t) = \frac{|\bm
v(t)|^{2}}{\mu T} + \frac{\mu}{T} {\rm Var}(\bm F_{\rm net})_t.
\label{eq:epr-transport-variance}
\end{equation}
 Thus, the EPR separates into a
contribution fixed by the current and an additional contribution
determined by fluctuations in net force.  This decomposition is exact at any
time $t$ and does not require linear dynamics, Gaussian statistics, or a steady
state.  Equation~\eqref{eq:epr-transport-variance} is the key equation that sets
up the optimization problem. For multiple stochastic channels, the same
decomposition applies componentwise when the associated Gaussian white noises
are mutually independent~\cite{DechantSasa2018}. Each current component admits
its own mean-transport and force-fluctuation contribution, while the mobilities
and bath temperatures can differ across stochastic channels.

Since the variance is non-negative, Eq.~\eqref{eq:epr-transport-variance}
implies $ \dot S_i(t) \geq {|\bm v(t)|^{2}}/{\mu T}$.  The lower bound
coincides with both the entropic current bound of Dechant and
Sasa~\cite{DechantSasa2018} and the Jensen entropy production
bound of Leighton and Sivak~\cite{Leighton2024JensenBoundEPR}.  Equality holds
only when ${\rm Var}(\bm F_{\rm net})_t=0$, so
Eq.~\eqref{eq:epr-transport-variance} additionally identifies the net force
fluctuation contribution as the exact saturation gap above the transport floor
associated with
current. For reciprocal linear systems, the bound is saturated when the
density is Gaussian and its covariance is time independent, even while its
mean continues to move.  %

We now use the geometry of the underlying force sectors to formulate the
minimum-entropy-production problem at prescribed current.
The resulting constrained optimization is equivalent to minimizing ${\rm
Var}(\bm F_{\rm net})_t$:
\begin{equation}
 \min_{\lambda} {\rm Var}(\bm F_{\rm net};\lambda)_t,
 \quad \text{subject to} \quad
 \bm v(t,\lambda)=\bm v_0(t).
\label{eq:two-force-fixed-transport-optimization}
\end{equation}
 Here $\lambda$ denotes the tunable physical parameters of the given model.  At
fixed
transport current $\bm v_0(t)$, the net force fluctuation ${\rm Var}(\bm
F_{\rm net};\lambda)_t$ constitutes the \textit{geometric waste}, proportional
to the residual
thermodynamic cost that can be minimized without altering the prescribed
current.

For the two-force decomposition, the cost function can be written at any time
$t$ as
\begin{align}
 {\rm Var}(\bm F_{\rm net})_t &= {\rm Var}(\bm F_{\rm
ext})_t +{\rm Var}(\bm F_{\rm info})_t  +2\,{\rm Cov}(\bm F_{\rm ext},\bm F_{\rm
info})_t, \nonumber
\end{align}
 with ${\rm Cov}(\bm F_{\rm ext},\bm F_{\rm
info})_t = \left\langle \Delta\bm F_{\rm ext}\cdot\Delta\bm F_{\rm info}
\right\rangle_t$, where $\Delta\bm F_{\rm ext} := \bm F_{\rm
ext}-\left\langle\bm
F_{\rm ext}\right\rangle_t$ etc.  The cross term captures the geometric
alignment or
anti-alignment of the fluctuations in the two force sectors.  The net force
variance can therefore be reduced through cancellation between the sector
variances and their negative covariance.

\begin{figure*}[t] \centering
\includegraphics[
width=\textwidth]{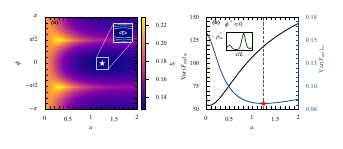}
\setlength{\abovecaptionskip}{-1.0cm} \caption{Entropy production rate (EPR) at
fixed transport current $v_0 = 0.2$, in 1D tilted biharmonic ratchet. (a) The
EPR landscape over the ratchet-shape parameters $(a,\phi)$;
the point optimizing Eq.~\ref{eq:two-force-fixed-transport-optimization} is
marked by a white star.
The inset magnifies the boxed region using the same color scale; colored
contours mark $\dot S_i=0.1265,\,0.1270,\,0.1275,\,0.1280$ from pale yellow
to cyan.
The refined optimum occurs at $a^*\approx 1.237$ and $\phi^*\approx0$, with
required bias $f^*\approx 0.632$,
optimal EPR $\dot S_i^*\approx 0.126$, and fractional geometric waste reduction $\mathcal G_{\rm waste}\approx0.542$, Eq.~\eqref{eq:G-waste-exp},
corresponding to removal of $54.2\%$ of the fluctuation cost relative to
its maximum on the scanned fixed current domain.
(b) The panel shows, along the $\phi^*\approx0$ slice, the NESS external force
variance on
the left axis and the NESS net force variance, on the right axis.
At the optimum (red star), the external force variance remains large,
while the net force variance is minimized and the force correlation
coefficient is $r^*_{\rm ss} \approx -0.9996$
[Eq.~\eqref{eq:corr-variance-constraint}]. Thus,
EPR reduction results from closely matched force sector
fluctuations rather than from suppressing the force
fluctuations alone. The inset in (b) shows the spatial profile of $\rho_{\rm
ss}$ within one periodic cell at the optimal point.} \label{fig:ratchet-epr}
\end{figure*} \par

\textit{Correlation--variance theorem.}--- To separate the geometric
organization of the two force sectors from their fluctuation magnitudes, we
introduce the normalized force-correlation coefficient for finite, nonzero
force-sector variances:
\begin{equation}
 r(t) =
\frac{{\rm Cov}(\bm F_{\rm ext},\bm F_{\rm info})_t} {\sqrt{{\rm Var}(\bm F_{\rm
ext})_t{\rm Var}(\bm F_{\rm info})_t}}, \qquad -1\le r(t)\le 1.
\end{equation}
 Here
$r(t)$ quantifies the alignment of the centered force fields: negative values
indicate that fluctuations of the external and information-theoretic forces tend
to oppose one another and thereby reduce the net force variance.  Importantly,
at NESS, the force correlation and fluctuation magnitudes are not independent.
As shown in~\ref{sec:ss-orthogonality}, the net and
information-theoretic force fluctuations satisfy the exact orthogonality
condition $\left\langle \Delta\bm F_{\rm net}\cdot \Delta\bm F_{\rm info}
\right\rangle_{\rm ss} = 0 $, which leads to:
\begin{align}
 {\rm Cov}(\bm F_{\rm
ext},\bm F_{\rm info})_{\rm ss} = -{\rm Var}(\bm F_{\rm info})_{\rm ss}.
\label{eq:ss-cov-lock}
\end{align}
Here and below, the subscript ${}_{\rm ss}$ indicates NESS. The coefficient
$r_{\rm ss}$ then becomes:
\begin{equation}
 r_{\rm ss} = -\sqrt{ \frac{{\rm Var}(\bm F_{\rm info})_{\rm
ss}} {{\rm Var}(\bm F_{\rm ext})_{\rm ss}} } = -k_B T \sqrt{ \frac{\mathcal
I[\rho_{\rm ss}]} {{\rm Var}(\bm F_{\rm ext})_{\rm ss}} },
\label{eq:corr-variance-constraint}
\end{equation}
where $\mathcal I[\rho_{\rm ss}]$ is the spatial Fisher information of the NESS
density $\rho_{\rm ss}$.
This identity, Eq.~\eqref{eq:corr-variance-constraint}, constitutes the
correlation--variance theorem. It has three
immediate consequences:
\textbf{(i)}~NESS correlation coefficient is restricted to $-1\le r_{\rm ss}<0$,
approaching zero when ${\rm Var}(\bm F_{\rm info})_{\rm ss}\ll{\rm Var}(\bm
F_{\rm ext})_{\rm ss}$.
This limit is relevant to strongly driven NESSs with only weak spatial
modulation of the steady state density $\rho_{\rm ss}$.
\textbf{(ii)}~Equation~\ref{eq:corr-variance-constraint} shows that the force
correlation
cannot be tuned independently of the force sector variances: changing their
relative
fluctuation magnitudes necessarily changes $r_{\rm ss}$.
\textbf{(iii)}~The Fisher information of the NESS density is constrained by
the external force variance; $ (k_BT)^2\mathcal I[\rho_{\rm ss}]
\leq {\rm Var}(\bm F_{\rm ext})_{\rm ss}$.

The case of perfect anticorrelation $r_{\rm ss}=-1$ is particularly relevant.
At NESS, $r_{\rm ss} = -1$ is attained if:
\begin{align}
 {{\rm Var}(\bm F_{\rm ext})_{\rm ss}} = {{\rm Var}(\bm F_{\rm
info})_{\rm ss}} = -{\rm Cov}(\bm F_{\rm ext},\bm F_{\rm info})_{\rm ss},
\nonumber
\end{align}
 which is equivalent to complete elimination of fluctuations
in the net force; ${{\rm Var}(\bm F_{\rm net})_{\rm ss}} = 0$, although its mean
need not vanish. The system can therefore sustain a nonzero transport current
with the entire EPR residing in the mean-transport contribution. A moving
harmonic trap realizes this cancellation when its Gaussian density moves
with the equilibrium width, yielding $\dot S_i(t)=|\bm v(t)|^2/(\mu T)$.
Although the density translates, the system entropy remains constant, so the
coefficient $r_{\rm ss} = -1$.

\begin{figure*}[t]
\hspace{-1cm}\includegraphics[
width=\textwidth]{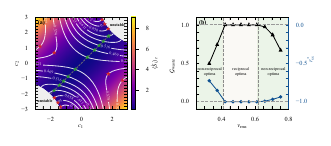}
\setlength{\abovecaptionskip}{-1.0cm} \caption{EPR optimization at fixed rms
current $v_{\rm rms}$ in a two-dimensional periodically driven nonreciprocal
linear system. (a) Cycle-averaged EPR $\langle\dot S_i\rangle_\tau$ in the
stable $(c_1,c_2)$ plane, with fixed $v_{\rm rms}$ contours. Stars mark branch
optima from Eq.~\ref{eq:two-force-fixed-transport-optimization}: green for
reciprocal and red for nonreciprocal states. The dashed gray line is
$c_1=c_2$; shaded corners are unstable, $k^2-c_1c_2\leq0$.
(b) Fractional geometric waste reduction $\mathcal G_{\rm waste}$ and NESS
correlation coefficient $r_{\rm ss}^*$ at branch optima versus $v_{\rm rms}$.
Off-white and light-green backgrounds identify reciprocal- and
nonreciprocal-optima intervals, respectively.} \label{fig:ou-contours}
\end{figure*}

We now demonstrate the optimization method for two paradigmatic model examples.
They differ in
dimensionality, linearity, potential landscape structure, driving protocol, and
asymptotic state.

\textit{Example I}.  --- As a first application, we consider a
one-dimensional overdamped Brownian motor, operating at NESS, in a periodic
biharmonic ratchet potential subject to a constant
bias~\cite{HanggiMarchesoni2009, Evstigneev2009, Ma2015,ChaconMartinez2021},
\begin{equation}
U(x)=A(a,\phi)\left[ \sin\left(\frac{2\pi x}{L}\right) - a\sin\left(\frac{4\pi
x}{L}+\phi\right) \right], \label{eq:main-ratchet-potential}
\end{equation}
where $a$ and $\phi$ control the strength and phase of the second harmonic, and
hence the asymmetry of the landscape.  The amplitude $A(a,\phi)$ is fixed so
that the barrier height $\Delta U=U_{\max}-U_{\min}$ remains constant as
$(a,\phi)$ vary, allowing us to change the ratchet geometry without changing its
energy scale (see~\ref{subsec:SM-periodic-current}
and~\ref{subsec:SM-tilted-ratchet}).

For each trial shape $(a,\phi)$, we determine the constant external bias $f$
numerically by enforcing the prescribed-current constraint
$v(a,\phi,f)=v_0$.  At the level of the Fokker–Planck dynamics, the bias $f$ may
be interpreted as the net constant force remaining after an opposing load has
been subtracted. The
resulting external force is $F_{\rm ext}=-\partial_x U+f$, while the
information-theoretic force is obtained from the corresponding NESS
density $F_{\rm info}=-k_BT\,\partial_x\ln\rho_{\rm ss}$. We evaluate
$\rho_{\rm ss}$ on $N=5000$ uniformly spaced points over one spatial period,
using $L=1$, $\mu=1$, and $k_BT=1$.
The same steady state density is used to compute the force averages,
variances, and covariance by numerical quadrature.  We then minimize the
fluctuation
contribution ${\rm Var}(F_{\rm net})_{\rm ss}$ over $(a,\phi)$, first on the
parameter grid and then by local numerical refinement
(see~\ref{subsec:SM-ratchet-force-moments} for details).

To quantify the removal of geometric waste, we
define the scan-dependent fractional reduction:
\begin{align}
\mathcal G_{\rm waste}:=1-
\frac{{\rm Var}(F_{\rm net})_{\rm ss}^{\min}}
{{\rm Var}(F_{\rm net})_{\rm ss}^{\max}}.
\label{eq:G-waste-exp}
\end{align}
In this ratio, the extrema are taken over the scanned parameter domain at the same
prescribed current. Values of $\mathcal G_{\rm waste}$ near unity indicate
that optimization has removed most of the fluctuation cost. For nonzero force
sector variances, the general NESS benchmark of complete removal,
$\mathcal G_{\rm waste}=1$, corresponds to perfect force anticorrelation,
$r_{\rm ss}^{*}=-1$, at which the optimized EPR reaches the transport floor
$v_0^2/(\mu T)$ in Eq.~\eqref{eq:epr-transport-variance}.

Figure~\ref{fig:ratchet-epr}(a) shows the resulting fixed current EPR landscape
at steady
state  over $(a,\phi)$.  For $v_0=0.2$ and $\Delta U=4$, the refined optimum
occurs at $a^*\approx
1.237$, $\phi^*\approx0$, with $f^*\approx 0.632$ and $\dot S_i^{\rm min}\approx
0.126$. The optimum gives $\mathcal G_{\rm waste}\approx0.542$,
corresponding to
removal of approximately $54.2\%$ of the fluctuation cost relative to its
maximum over the scanned fixed current domain.

Figure~\ref{fig:ratchet-epr}(b) shows
${\rm Var}(F_{\rm ext})_{\rm ss}$ and ${\rm Var}(F_{\rm net})_{\rm ss}$ along
the $\phi^*=0$ slice, with the bias readjusted at each $a$ to maintain $v_0$.
As $a$ approaches $a^*$, the net force variance reaches its minimum, while
${\rm Var}(F_{\rm ext})_{\rm ss}$ remains large. The underlying force-sector
statistics show that this reduction results from the near matching of
${\rm Var}(F_{\rm info})_{\rm ss}$ and ${\rm Var}(F_{\rm ext})_{\rm ss}$,
which, through Eq.~\ref{eq:corr-variance-constraint}, gives nearly perfect
anticorrelation, $r^*_{\rm ss}\approx-0.9996$. Thus, EPR reduction at fixed
current arises from matching force-sector fluctuations rather than
suppressing the fluctuations of each force separately.

\textit{Example II}. --- Motivated by experiments on controllable nonreciprocal
interactions in coupled
stochastic systems~\cite{Lisin2020, Liska2024,Reisenbauer2024}, we next consider
a two-dimensional periodically driven linear system: $ \dot{\bm x} =
\mu\left[-A\bm x+\bm f(t)\right]
+\sqrt{2D}\,\bm\eta(t)$, where $\bm\eta(t)$ is a vector of independent Gaussian
white
noises. The drift matrix $A$ and external
drive $\bm f(t)$ are specified by (see~\ref{sec:2d-ou-optimization} and
Ref.~\cite{Risken1989Fokker}):
\begin{equation}
 A=
\begin{pmatrix}
 k & c_1 \\ c_2 & k
\end{pmatrix}
, \qquad \bm f(t)=
\begin{pmatrix}
 f_0\cos(\omega t) \\ 0
\end{pmatrix}
.
\end{equation}
The periodic drive acts only along the first coordinate, while the second
responds through the cross-coupling between the two stochastic degrees of
freedom. The coefficients $c_1$ and $c_2$ control the two directions of
coupling, with $c_1\neq c_2$ corresponding to nonreciprocity. For $k>0$,
the dynamics is stable when $\det A=k^2-c_1c_2>0$.

We scan the stable $(c_1,c_2)$ region with $k=2$, $f_0=1.2$, $\omega=1.1$,
and $\mu=1$. We characterize transport by the rms current:
\begin{equation}
 v_{\rm rms} =
\sqrt{\left\langle|\dot{\bm m}(t)|^2\right\rangle_\tau}, \qquad \bm
m(t)=\langle\bm x(t)\rangle_t,
\end{equation}
where $\langle\cdot\rangle_\tau$ denotes a time average over one cycle.
The rms current is a natural scalar transport measure for a periodically
driven system. %
For each prescribed $v_{\rm rms}$, the cycle-averaged mean-transport
contribution to the EPR is fixed. We therefore minimize
${\rm Var}(\bm F_{\rm net})_{\rm ss}$ over $(c_1,c_2)$ along the admissible
fixed current contours.

For this model, we evaluate the fraction
$\mathcal G_{\rm waste}$, from \eqref{eq:G-waste-exp}, using the minimum and maximum of
${\rm Var}(\bm F_{\rm net})_{\rm ss}$ along the same fixed $v_{\rm rms}$
contour within the scanned stable domain. Here complete removal brings the
optimized cycle-averaged EPR to the transport floor
$v_{\rm rms}^2/(\mu T)$, obtained by 
Eq.~\eqref{eq:epr-transport-variance}.

Figure~\ref{fig:ou-contours}(a) shows the cycle-averaged EPR landscape and
fixed $v_{\rm rms}$
 contours, in the $(c_1,c_2)$ plane, within the stable region. Nonreciprocal
coupling produces a finite geometric waste term in the Gaussian dynamics through
the coupling mismatch $c_1-c_2$.
 Because this waste varies with $(c_1,c_2)$, different points on the same
fixed $v_{\rm rms}$
contour sustain the same rms current at different EPR rates, and the
 constrained optimization selects the point with the smallest waste.

Figure~\ref{fig:ou-contours}(b) shows the optimized correlation coefficient
$r_{\rm ss}^*$ and fractional geometric waste reduction as functions of
$v_{\rm rms}$, revealing three regimes. At low and high currents, the
prescribed $v_{\rm rms}$ lies outside the range attainable by stable
reciprocal coupling. Breaking reciprocity extends this range, but the
constrained optima retain a finite fluctuations cost. These optima
can still achieve $\mathcal G_{\rm waste}\approx0.5$ or more.

Over an intermediate range, the contours intersect the reciprocal manifold
$c_1=c_2$, corresponding to coupled harmonic systems. For these reciprocal
states, ${\rm Var}(\bm F_{\rm net})_{\rm ss}=0$,
and therefore their cycle-averaged EPR at fixed rms current attains the
transport floor.
The numerical optimizer selects a point on this manifold whenever the
prescribed $v_{\rm rms}$ is accessible, providing a consistency check
on the constrained optimization for this model. The resulting optima
satisfy $r_{\rm ss}^{*}\approx-1$ and
$\mathcal G_{\rm waste}\approx1$, consistent with the exact cancellation
predicted by the correlation--variance theorem,
Eq.~\ref{eq:corr-variance-constraint}.

\textit{Outlook}.  --- The two-force construction ($\bm F_{\rm ext}$ \& $\bm
F_{\rm info}$) extends to multiple physical force sectors, with $\bm F_{\rm
ext}=\sum_\alpha\bm F_\alpha$%
, where hidden forces and their correlations contribute to the thermodynamic
cost, together with the known forces including active
forces~\cite{DiTerlizzi2024}. %
The optimization can likewise accommodate multiple macroscopic
observables, for example by maximizing one current at fixed entropy production
while maintaining other currents. It can also be extended beyond the transport
current considered here, which corresponds to a constant weighting in the
generalized-current formulation, to  nonuniformly weighted
currents~\cite{DechantSasa2018}. More broadly, the problem studied here belongs
to a larger class of inverse-design problems in which dissipation and
macroscopic observables play complementary roles as objectives and constraints.

These predictions are experimentally testable in Brownian ratchets with tunable
potential
landscapes~\cite{Evstigneev2008,Lau2016,LeonMontiel2017,Paneru2021,Saha2021}.
Microfluidic channels provide a natural platform for such tests.
To test the predicted EPR reduction, one could vary the landscape-shape
parameters while readjusting the bias to maintain a fixed mean particle
transport current, and measure the EPR of the resulting NESS.
The external force is known from the imposed landscape
and bias, while $\bm F_{\rm info}=-k_BT\,\bm\nabla\ln\rho_{\rm ss}$ can be
reconstructed from the measured NESS density, allowing the force
variances and correlations entering the optimization to be determined directly.

The same principle can be tested in systems with tunable nonreciprocal
interactions~\cite{LoosKlapp2020,ZhangGarciaMillan2023} by independently varying
the directional
couplings and measuring the resulting transport and dissipation rate.
Our results
predict a finite current range over which the minimum-EPR state is
reciprocal and the fluctuation cost vanishes. Outside this range,
nonreciprocity extends the accessible current range beyond that of the
stable reciprocal system, with the optimal operating state retaining a finite
fluctuation cost. Measuring the optimized cycle-averaged EPR together with
the force variances and correlations at fixed rms current would provide a
direct test of the correlation--variance mechanism described here.

 \bibliographystyle{apsrev4-2} \bibliography{references}

@article{DiTerlizzi2024,
  author  = {Di Terlizzi, I. and Gironella, M. and Herraez-Aguilar, D. and Betz, T. and Monroy, F. and Baiesi, M. and Ritort, F.},
  title   = {Variance sum rule for entropy production},
  journal = {Science},
  volume  = {383},
  number  = {6686},
  pages   = {971--976},
  year    = {2024},
  doi     = {10.1126/science.adh1823}
}

@article{Sekimoto1998Langevin,
  author  = {Sekimoto, K.},
  title   = {Langevin {E}quation and {T}hermodynamics},
  journal = {Prog. Theor. Phys. Suppl.},
  volume  = {130},
  pages   = {17--27},
  year    = {1998},
  doi     = {10.1143/PTPS.130.17}
}

@article{Seifert2012Stochastic,
  author  = {Seifert, U.},
  title   = {Stochastic thermodynamics, fluctuation theorems and molecular machines},
  journal = {Rep. Prog. Phys.},
  volume  = {75},
  pages   = {126001},
  year    = {2012},
  doi     = {10.1088/0034-4885/75/12/126001}
}

@article{BaratoSeifert2015,
  title = {Thermodynamic Uncertainty Relation for Biomolecular Processes},
  author = {Barato, Andre C. and Seifert, Udo},
  journal = {Phys. Rev. Lett.},
  volume = {114},
  issue = {15},
  pages = {158101},
  numpages = {5},
  year = {2015},
  month = {Apr},
  publisher = {American Physical Society},
  doi = {10.1103/PhysRevLett.114.158101},
  url = {https://link.aps.org/doi/10.1103/PhysRevLett.114.158101}
}

@article{Gingrich2016Dissipation,
  author  = {Gingrich, T. R. and Horowitz, J. M. and Perunov, N. and England, J. L.},
  title   = {Dissipation {B}ounds {A}ll {S}teady-{S}tate {C}urrent {F}luctuations},
  journal = {Phys. Rev. Lett.},
  volume  = {116},
  pages   = {120601},
  year    = {2016},
  doi     = {10.1103/PhysRevLett.116.120601}
}

@article{Nicholson2020TimeInformation,
  author  = {Nicholson, S. B. and Garc{\'\i}a-Pintos, L. P. and del Campo, A. and Green, J. R.},
  title   = {Time--information uncertainty relations in thermodynamics},
  journal = {Nat. Phys.},
  volume  = {16},
  pages   = {1211--1215},
  year    = {2020},
  doi     = {10.1038/s41567-020-0981-y}
}

@book{Risken1989Fokker,
  author    = {Risken, H},
  title     = {The Fokker-Planck Equation: Methods of Solution and Applications},
  year      = {1996},
  edition   = {2},
  publisher = {Springer},
  address   = {Berlin, Heidelberg},
  series    = {Springer Series in Synergetics},
  doi       = {10.1007/978-3-642-61544-3},
  isbn      = {978-3-642-61544-3}
}

@article{horowitz2020thermodynamic,
  title={Thermodynamic uncertainty relations constrain non-equilibrium fluctuations},
  author={Horowitz, J. M. and Gingrich, T. R.},
  journal={Nat. Phys.},
  volume={16},
  number={1},
  pages={15--20},
  year={2020},
  publisher={Nature Publishing Group UK London},
  doi = {10.1038/s41567-019-0702-6}
}

@book{glansdorff1971thermodynamic,
  author    = {Glansdorff, P. and Prigogine, I.},
  title     = {Thermodynamic Theory of Structure, Stability and Fluctuations},
  publisher = {Wiley-Interscience},
  address   = {New York},
  year      = {1971},
  isbn      = {978-0471302803}
}

@article{DechantSasa2018CurrentFluctuations,
  author  = {Dechant, A. and Sasa, S.-i.},
  title   = {Current fluctuations and transport efficiency for general {L}angevin systems},
  journal = {J. Stat. Mech.},
  volume  = {2018},
  pages   = {063209},
  year    = {2018},
  doi     = {10.1088/1742-5468/aac91a}
}

@article{Aurell2011OptimalProtocols,
  author  = {Aurell, E. and Mej{\'\i}a-Monasterio, C. and Muratore-Ginanneschi, P.},
  title   = {Optimal protocols and optimal transport in stochastic thermodynamics},
  journal = {Phys. Rev. Lett.},
  volume  = {106},
  pages   = {250601},
  year    = {2011},
  doi     = {10.1103/PhysRevLett.106.250601}
}

@article{VanVuSaito2023ThermodynamicUnification,
  author  = {Van Vu, T. and Saito, K.},
  title   = {Thermodynamic unification of optimal transport: Thermodynamic uncertainty relation, minimum dissipation, and thermodynamic speed limits},
  journal = {Phys. Rev. X},
  volume  = {13},
  pages   = {011013},
  year    = {2023},
  doi     = {10.1103/PhysRevX.13.011013}
}

@article{Reimann2002BrownianMotors,
  author  = {Reimann, P.},
  title   = {Brownian motors: noisy transport far from equilibrium},
  journal = {Phys. Rep.},
  volume  = {361},
  number  = {2--4},
  pages   = {57--265},
  year    = {2002},
  issn    = {0370-1573},
  doi     = {10.1016/S0370-1573(01)00081-3},
  url     = {https://www.sciencedirect.com/science/article/pii/S0370157301000813}
}

@article{Leighton2024JensenBoundEPR,
  title = {Jensen bound for the entropy production rate in stochastic thermodynamics},
  author = {Leighton, Matthew P. and Sivak, David A.},
  journal = {Phys. Rev. E},
  volume = {109},
  issue = {1},
  pages = {L012101},
  numpages = {7},
  year = {2024},
  month = {Jan},
  publisher = {American Physical Society},
  doi = {10.1103/PhysRevE.109.L012101},
  url = {https://link.aps.org/doi/10.1103/PhysRevE.109.L012101}
}

@article{Zhong2024BeyondLinearResponse,
  title = {Beyond Linear Response: Equivalence between Thermodynamic Geometry and Optimal Transport},
  author = {Zhong, Adrianne and DeWeese, Michael R.},
  journal = {Phys. Rev. Lett.},
  volume = {133},
  issue = {5},
  pages = {057102},
  numpages = {9},
  year = {2024},
  month = {Jul},
  publisher = {American Physical Society},
  doi = {10.1103/PhysRevLett.133.057102},
  url = {https://link.aps.org/doi/10.1103/PhysRevLett.133.057102}
}

@article{Sivak2012ThermodynamicMetrics,
  title = {Thermodynamic Metrics and Optimal Paths},
  author = {Sivak, David A. and Crooks, Gavin E.},
  journal = {Phys. Rev. Lett.},
  volume = {108},
  issue = {19},
  pages = {190602},
  numpages = {5},
  year = {2012},
  month = {May},
  publisher = {American Physical Society},
  doi = {10.1103/PhysRevLett.108.190602}
}

@article{Dechant2022MinimumEntropyProduction,
  title = {Minimum entropy production, detailed balance and {W}asserstein distance for continuous-time {M}arkov processes},
  author = {Dechant, Andreas},
  journal = {J. Phys. A: Math. Theor.},
  volume = {55},
  pages = {094001},
  year = {2022},
  doi = {10.1088/1751-8121/ac4ac0}
}

@article{JulicherAjdariProst1997ModelingMolecularMotors,
  title = {Modeling molecular motors},
  author = {J{\"u}licher, Frank and Ajdari, Armand and Prost, Jacques},
  journal = {Rev. Mod. Phys.},
  volume = {69},
  issue = {4},
  pages = {1269--1282},
  numpages = {0},
  year = {1997},
  month = {Oct},
  publisher = {American Physical Society},
  doi = {10.1103/RevModPhys.69.1269},
  url = {https://link.aps.org/doi/10.1103/RevModPhys.69.1269}
}

@article{DechantSasa2018,
  title = {Entropic bounds on currents in Langevin systems},
  author = {Dechant, Andreas and Sasa, Shin-ichi},
  journal = {Phys. Rev. E},
  volume = {97},
  issue = {6},
  pages = {062101},
  numpages = {16},
  year = {2018},
  month = {Jun},
  publisher = {American Physical Society},
  doi = {10.1103/PhysRevE.97.062101},
  url = {https://link.aps.org/doi/10.1103/PhysRevE.97.062101}
}

@article{BlickleBechinger2012RealizationMicrometreSizedStochasticHeatEngine,
  title = {Realization of a micrometre-sized stochastic heat engine},
  author = {Blickle, V. and Bechinger, C.},
  journal = {Nat. Phys.},
  volume = {8},
  pages = {143--146},
  year = {2012},
  doi = {10.1038/nphys2163},
  url = {https://doi.org/10.1038/nphys2163}
}

@article{Lau2016,
  title = {Identification of two mechanisms for current production in a biharmonic flashing electron ratchet},
  author = {Lau, Bryan and Kedem, Ofer and Ratner, Mark A. and Weiss, Emily A.},
  journal = {Phys. Rev. E},
  volume = {93},
  issue = {6},
  pages = {062128},
  numpages = {9},
  year = {2016},
  month = {Jun},
  publisher = {American Physical Society},
  doi = {10.1103/PhysRevE.93.062128},
  url = {https://link.aps.org/doi/10.1103/PhysRevE.93.062128}
}

@article{Zulkowski2015,
  title = {Optimal control of overdamped systems},
  author = {Zulkowski, Patrick R. and DeWeese, Michael R.},
  journal = {Phys. Rev. E},
  volume = {92},
  issue = {3},
  pages = {032117},
  numpages = {9},
  year = {2015},
  month = {Sep},
  publisher = {American Physical Society},
  doi = {10.1103/PhysRevE.92.032117},
  url = {https://link.aps.org/doi/10.1103/PhysRevE.92.032117}
}

@article{Ma2015,
  title = {Colloidal dynamics over a tilted periodic potential: Nonequilibrium steady-state distributions},
  author = {Ma, Xiao-guang and Lai, Pik-Yin and Ackerson, Bruce J. and Tong, Penger},
  journal = {Phys. Rev. E},
  volume = {91},
  issue = {4},
  pages = {042306},
  numpages = {12},
  year = {2015},
  month = {Apr},
  publisher = {American Physical Society},
  doi = {10.1103/PhysRevE.91.042306},
  url = {https://link.aps.org/doi/10.1103/PhysRevE.91.042306}
}

@article{LeonMontiel2017,
  title = {Noise-enabled optical ratchets},
  author = {Le{\'{o}}n-Montiel, Roberto de J. and Quinto-Su, Pedro A.},
  journal = {Sci. Rep.},
  volume = {7},
  pages = {44287},
  year = {2017},
  doi = {10.1038/srep44287},
  url = {https://doi.org/10.1038/srep44287}
}

@article{Paneru2021,
  title = {Transport and Diffusion Enhancement in Experimentally Realized Non-Gaussian Correlated Ratchets},
  author = {Paneru, Govind and Park, Jin Tae and Pak, Hyuk Kyu},
  journal = {J. Phys. Chem. Lett.},
  volume = {12},
  number = {45},
  pages = {11078--11084},
  year = {2021},
  month = {Nov},
  doi = {10.1021/acs.jpclett.1c03037},
  url = {https://doi.org/10.1021/acs.jpclett.1c03037}
}

@article{Saha2021,
  title = {Maximizing power and velocity of an information engine},
  author = {Saha, T. K. and Lucero, J. N. E. and Ehrich, J. and Sivak, D. A. and Bechhoefer, J.},
  journal = {Proc. Natl. Acad. Sci. U.S.A.},
  volume = {118},
  number = {20},
  pages = {e2023356118},
  year = {2021},
  doi = {10.1073/pnas.2023356118},
  url = {https://doi.org/10.1073/pnas.2023356118}
}

@article{LiToyabe2020,
  title = {Efficiencies of molecular motors: a comprehensible overview},
  author = {Li, C. B. and Toyabe, S.},
  journal = {Biophys. Rev.},
  volume = {12},
  number = {2},
  pages = {419--423},
  year = {2020},
  month = {Apr},
  doi = {10.1007/s12551-020-00672-x},
  url = {https://doi.org/10.1007/s12551-020-00672-x},
  pmid = {32170586},
  pmcid = {PMC7242604}
}

@article{Derenyi1999,
  title = {Generalized Efficiency and its Application to Microscopic Engines},
  author = {Der{\'e}nyi, Imre and Bier, Martin and Astumian, R. Dean},
  journal = {Phys. Rev. Lett.},
  volume = {83},
  issue = {5},
  pages = {903--906},
  numpages = {0},
  year = {1999},
  month = {Aug},
  publisher = {American Physical Society},
  doi = {10.1103/PhysRevLett.83.903},
  url = {https://link.aps.org/doi/10.1103/PhysRevLett.83.903}
}

@article{HanggiMarchesoni2009,
  title = {Artificial Brownian motors: Controlling transport on the nanoscale},
  author = {H{\"a}nggi, Peter and Marchesoni, Fabio},
  journal = {Rev. Mod. Phys.},
  volume = {81},
  issue = {1},
  pages = {387--442},
  numpages = {0},
  year = {2009},
  month = {Mar},
  publisher = {American Physical Society},
  doi = {10.1103/RevModPhys.81.387},
  url = {https://link.aps.org/doi/10.1103/RevModPhys.81.387}
}

@article{ChaconMartinez2021,
  author = {Chac{\'o}n, Ricardo and Mart{\'i}nez, Pedro J.},
  title = {Exact Universal Excitation Waveform for Optimal Enhancement of Directed Ratchet Transport},
  journal = {Int. J. Bifurcation Chaos},
  volume = {31},
  number = {07},
  pages = {2150109},
  year = {2021},
  doi = {10.1142/S0218127421501091},
  url = {https://doi.org/10.1142/S0218127421501091}
}

@article{Liska2024,
  title = {{PT}-like phase transition and limit cycle oscillations in non-reciprocally coupled optomechanical oscillators levitated in vacuum},
  author = {Li{\v{s}}ka, Vojt{\v{e}}ch and Zem{\'a}nkov{\'a}, Tereza and J{\'a}kl, Petr and {\v{S}}iler, Martin and Simpson, Stephen H. and Zem{\'a}nek, Pavel and Brzobohat{\'y}, Oto},
  journal = {Nat. Phys.},
  volume = {20},
  pages = {1622--1628},
  year = {2024},
  doi = {10.1038/s41567-024-02590-1},
  url = {https://doi.org/10.1038/s41567-024-02590-1}
}

@article{Reisenbauer2024,
  title = {Non-Hermitian dynamics and non-reciprocity of optically coupled nanoparticles},
  author = {Reisenbauer, Manuel and Rudolph, Henning and Egyed, Livia and Hornberger, Klaus and Zasedatelev, Anton V. and Abuzarli, Murad and Stickler, Benjamin A. and Deli{\'c}, Uro{\v{s}}},
  journal = {Nat. Phys.},
  volume = {20},
  pages = {1629--1635},
  year = {2024},
  doi = {10.1038/s41567-024-02589-8},
  url = {https://doi.org/10.1038/s41567-024-02589-8}
}

@article{Lisin2020,
  title = {Experimental study of the nonreciprocal effective interactions between microparticles in an anisotropic plasma},
  author = {Lisin, E. A. and Petrov, O. F. and Sametov, E. A. and Vaulina, O. S. and Statsenko, K. B. and Vasiliev, M. M. and Carmona-Reyes, J. and Hyde, T. W.},
  journal = {Sci. Rep.},
  volume = {10},
  number = {1},
  pages = {13653},
  year = {2020},
  month = {Aug},
  doi = {10.1038/s41598-020-70441-z},
  url = {https://doi.org/10.1038/s41598-020-70441-z},
  pmid = {32788600},
  pmcid = {PMC7423964}
}

@article{Evstigneev2008,
  title = {Diffusion of colloidal particles in a tilted periodic potential: Theory versus experiment},
  author = {Evstigneev, Mykhaylo and Zvyagolskaya, Olga and Bleil, Stefan and Eichhorn, Ralf and Bechinger, Clemens and Reimann, Peter},
  journal = {Phys. Rev. E},
  volume = {77},
  issue = {4},
  pages = {041107},
  numpages = {4},
  year = {2008},
  month = {Apr},
  publisher = {American Physical Society},
  doi = {10.1103/PhysRevE.77.041107},
  url = {https://link.aps.org/doi/10.1103/PhysRevE.77.041107}
}

@article{Evstigneev2009,
  title = {Interaction-controlled Brownian motion in a tilted periodic potential},
  author = {Evstigneev, Mykhaylo and von Gehlen, Sebastian and Reimann, Peter},
  journal = {Phys. Rev. E},
  volume = {79},
  issue = {1},
  pages = {011116},
  numpages = {8},
  year = {2009},
  month = {Jan},
  publisher = {American Physical Society},
  doi = {10.1103/PhysRevE.79.011116},
  url = {https://link.aps.org/doi/10.1103/PhysRevE.79.011116}
}

@article{LoosKlapp2020,
  title = {Irreversibility, heat and information flows induced by non-reciprocal interactions},
  author = {Loos, Sarah A. M. and Klapp, Sabine H. L.},
  journal = {New J. Phys.},
  volume = {22},
  number = {12},
  pages = {123051},
  year = {2020},
  month = {Dec},
  doi = {10.1088/1367-2630/abcc1e},
  url = {https://doi.org/10.1088/1367-2630/abcc1e}
}

@misc{aghion_das_2026,
  title = {Force Geometry and Irreversibility in Nonequilibrium Overdamped Dynamics},
  author = {Aghion, Erez and Das, Swetamber},
  year = {2026},
  eprint = {2603.29416},
  archivePrefix = {arXiv},
  primaryClass = {cond-mat.stat-mech},
  url = {https://arxiv.org/abs/2603.29416}
}

@article{VoVuHasegawa2022,
  title = {Unified thermodynamic--kinetic uncertainty relation},
  author = {Vo, Van Tuan and Van Vu, Tan and Hasegawa, Yoshihiko},
  journal = {J. Phys. A: Math. Theor.},
  volume = {55},
  number = {40},
  pages = {405004},
  year = {2022},
  month = {Sep},
  doi = {10.1088/1751-8121/ac9099},
  url = {https://doi.org/10.1088/1751-8121/ac9099}
}

@article{ZhangGarciaMillan2023,
  title = {Entropy production of nonreciprocal interactions},
  author = {Zhang, Ziluo and Garcia-Millan, Rosalba},
  journal = {Phys. Rev. Res.},
  volume = {5},
  issue = {2},
  pages = {L022033},
  numpages = {6},
  year = {2023},
  month = {May},
  publisher = {American Physical Society},
  doi = {10.1103/PhysRevResearch.5.L022033},
  url = {https://link.aps.org/doi/10.1103/PhysRevResearch.5.L022033}
}

@article{Schwemmer2018,
  title = {Experimental Observation of Current Reversal in a Rocking Brownian Motor},
  author = {Schwemmer, Christian and Fringes, Stefan and Duerig, Urs and Ryu, Yu Kyoung and Knoll, Armin W.},
  journal = {Phys. Rev. Lett.},
  volume = {121},
  issue = {10},
  pages = {104102},
  numpages = {6},
  year = {2018},
  month = {Sep},
  publisher = {American Physical Society},
  doi = {10.1103/PhysRevLett.121.104102},
  url = {https://link.aps.org/doi/10.1103/PhysRevLett.121.104102}
}

@article{SpiechowiczLuczka2024,
  title = {Intriguing properties of transport at the microscales: Langevin equation approach},
  author = {Spiechowicz, Jakub and {\L}uczka, Jerzy},
  journal = {Eur. Phys. J. B},
  volume = {97},
  pages = {89},
  year = {2024},
  doi = {10.1140/epjb/s10051-024-00718-z},
  url = {https://doi.org/10.1140/epjb/s10051-024-00718-z}
}

@article{Spiechowicz2014,
  title = {Brownian motors in the microscale domain: Enhancement of efficiency by noise},
  author = {Spiechowicz, J. and H{\"a}nggi, P. and {\L}uczka, J.},
  journal = {Phys. Rev. E},
  volume = {90},
  issue = {3},
  pages = {032104},
  numpages = {5},
  year = {2014},
  month = {Sep},
  publisher = {American Physical Society},
  doi = {10.1103/PhysRevE.90.032104},
  url = {https://link.aps.org/doi/10.1103/PhysRevE.90.032104}
}

@article{YangBevan2020,
  title = {Cargo capture and transport by colloidal swarms},
  author = {Yang, Yuguang and Bevan, Michael A.},
  journal = {Sci. Adv.},
  volume = {6},
  pages = {eaay7679},
  year = {2020},
  doi = {10.1126/sciadv.aay7679},
  url = {https://doi.org/10.1126/sciadv.aay7679}
}

@article{Demirors2017,
  title = {Colloidal shuttles for programmable cargo transport},
  author = {Demir{\"o}rs, Ahmet F. and Eichenseher, Fritz and Loessner, Martin J. and Studart, Andr{\'e} R.},
  journal = {Nat. Commun.},
  volume = {8},
  pages = {1872},
  year = {2017},
  doi = {10.1038/s41467-017-01956-9},
  url = {https://doi.org/10.1038/s41467-017-01956-9}
}

@book{Prigogine1967,
  author = {Prigogine, Ilya},
  title = {Introduction to Thermodynamics of Irreversible Processes},
  edition = {3},
  publisher = {Interscience Publishers},
  address = {New York},
  year = {1967}
}

@article{Leighton2022,
  title = {Dynamic and Thermodynamic Bounds for Collective Motor-Driven Transport},
  author = {Leighton, Matthew P. and Sivak, David A.},
  journal = {Phys. Rev. Lett.},
  volume = {129},
  issue = {11},
  pages = {118102},
  numpages = {7},
  year = {2022},
  month = {Sep},
  publisher = {American Physical Society},
  doi = {10.1103/PhysRevLett.129.118102},
  url = {https://link.aps.org/doi/10.1103/PhysRevLett.129.118102}
}

@article{DieballGodec2024,
  title = {Thermodynamic Bounds on Generalized Transport: From Single-Molecule to Bulk Observables},
  author = {Dieball, Cai and Godec, Alja{\v{z}}},
  journal = {Phys. Rev. Lett.},
  volume = {133},
  issue = {6},
  pages = {067101},
  numpages = {7},
  year = {2024},
  month = {Aug},
  publisher = {American Physical Society},
  doi = {10.1103/PhysRevLett.133.067101},
  url = {https://link.aps.org/doi/10.1103/PhysRevLett.133.067101}
}

@article{Shiraishi2018,
  title = {Speed Limit for Classical Stochastic Processes},
  author = {Shiraishi, Naoto and Funo, Ken and Saito, Keiji},
  journal = {Phys. Rev. Lett.},
  volume = {121},
  issue = {7},
  pages = {070601},
  numpages = {6},
  year = {2018},
  month = {Aug},
  publisher = {American Physical Society},
  doi = {10.1103/PhysRevLett.121.070601},
  url = {https://link.aps.org/doi/10.1103/PhysRevLett.121.070601}
}

@article{Li2019QuantifyingDissipation,
  title = {Quantifying dissipation using fluctuating currents},
  author = {Li, Junang and Horowitz, Jordan M. and Gingrich, Todd R. and Fakhri, Nikta},
  journal = {Nat. Commun.},
  volume = {10},
  pages = {1666},
  year = {2019},
  doi = {10.1038/s41467-019-09631-x},
  url = {https://doi.org/10.1038/s41467-019-09631-x}
}

@article{FrishRon2020,
  title = {Learning Force Fields from Stochastic Trajectories},
  author = {Frishman, Anna and Ronceray, Pierre},
  journal = {Phys. Rev. X},
  volume = {10},
  issue = {2},
  pages = {021009},
  numpages = {32},
  year = {2020},
  month = {Apr},
  publisher = {American Physical Society},
  doi = {10.1103/PhysRevX.10.021009},
  url = {https://link.aps.org/doi/10.1103/PhysRevX.10.021009}
}

\clearpage  \onecolumngrid

\begin{center} \textbf{\large Supplemental Material:}\\[6pt] \textbf{\large
Minimizing Entropy Production at Fixed Transport Current via Force
Geometry}\\[10pt]

\textbf{Erez Aghion}$^{1,*}$ and \textbf{Swetamber Das}$^{2,\dagger}$\\[6pt]
{\small
\textit{$^{1}$Department of Physics, University of Louisiana at Lafayette,
Lafayette, LA 70504, USA}\\
\textit{$^{2}$Department of Physics, School of Engineering and Sciences,
SRM University-AP,}\\
\textit{Amaravati, Mangalagiri 522240, Andhra Pradesh, India}\\[4pt]
$^{*}$\texttt{erez.aghion@louisiana.edu}\qquad
$^{\dagger}$\texttt{swetamber.p@srmap.edu.in}
}

\end{center}

\vspace{10pt}

\setcounter{equation}{0} \setcounter{figure}{0} \setcounter{section}{0}

\renewcommand{\thesection}{SM~\Roman{section}} \setcounter{secnumdepth}{3}
\renewcommand{\thesubsection}{\Alph{subsection}}
\renewcommand{\thesubsubsection}{\thesubsection.\arabic{subsubsection}}
\renewcommand{\theequation}{S\arabic{equation}}
\renewcommand{\thefigure}{S\arabic{figure}}
\renewcommand{\theHfigure}{SM.\arabic{figure}}

\twocolumngrid

\section{Mean transport current and force decomposition}
\label{sec:SM-mean-current}

We derive the mean transport current from the evolution of the probability
density, without assuming a steady state. We consider overdamped dynamics in
$d$-dimensional physical space with constant scalar mobility $\mu$ and
diffusion coefficient $D=\mu k_BT$. The normalized density
$\rho(\bm x,t)$ obeys the Fokker--Planck equation
\begin{equation*}
 \partial_t\rho=-\bm\nabla\cdot\bm J,
 \qquad
 \bm J=\mu\rho\,\bm F_{\rm ext}-D\bm\nabla\rho.
\end{equation*}

\subsection{Mean transport current}
Throughout, $\langle\cdot\rangle_t$ denotes an ensemble average over the
instantaneous density $\rho(\bm x,t)$ at time $t$. We assume that the required
moments
exist and that the usual regularity and vanishing-boundary conditions hold.

Integration by parts, understood componentwise, gives
\begin{align*}
 \frac{d\langle\bm x\rangle_t}{dt}
 &=\frac{d}{dt}\int_\Omega d\bm x\,\bm x\rho(\bm x,t)=\int_\Omega d\bm x\,\bm
x\,\partial_t\rho(\bm x,t)\\
 &=-\int_\Omega d\bm x\,\bm x\,(\bm\nabla\cdot\bm J(\bm x,t))\\
 &=\int_\Omega d\bm x\,\bm J(\bm x,t).
\end{align*}
Here $\bm x$ is a time-independent integration variable: the time derivative
acts only on $\rho$ and $\int_\Omega$ denotes an integral over the entire space.
For simplicity, we drop the subscript $\Omega$ henceforth.

The mean transport current is
\begin{equation*}
 \bm v(t):=\frac{d\langle\bm x\rangle_t}{dt}
 =\int d\bm x\,\bm J(\bm x,t).
\end{equation*}
This is the same as the mean particle current
discussed in Ref.~\cite{Reimann2002BrownianMotors}.
Defining the local probability-current velocity on the support of $\rho$ by
\begin{equation*}
 \bm u(\bm x,t):=\frac{\bm J(\bm x,t)}{\rho(\bm x,t)},
\end{equation*}
we obtain $\bm v(t)=\langle\bm u\rangle_t$. The local velocity $\bm u(\bm x,t)$
and its ensemble mean $\bm v(t)$ are distinct quantities.
For periodic systems, the corresponding derivation using the unwrapped
position and the reduced within-cell density is given in
Sec.~\ref{subsec:SM-periodic-current}.

\subsection{Force decomposition}

Using the Einstein relation, the probability current can be written as
\begin{align*}
 \bm J
 &=\mu\rho\bigl(\bm F_{\rm ext}-k_BT\bm\nabla\ln\rho\bigr)\\
 &=\mu\rho\bigl(\bm F_{\rm ext}+\bm F_{\rm info}\bigr)
 =\mu\rho\,\bm F_{\rm net},
\end{align*}
where
\begin{equation*}
 \bm F_{\rm info}=-k_BT\bm\nabla\ln\rho,
 \qquad
 \bm F_{\rm net}=\bm F_{\rm ext}+\bm F_{\rm info}.
\end{equation*}
Consequently, $\bm u=\mu\bm F_{\rm net}$. Under the stated boundary conditions,
\begin{align*}
 \langle\bm F_{\rm info}\rangle_t
 &=-k_BT\int d\bm x\,\rho\,\bm\nabla\ln\rho\\
 &=-k_BT\int d\bm x\,\bm\nabla\rho=\bm 0.
\end{align*}
The mean transport current therefore satisfies
\begin{align*}
 \bm v(t)
 &=\frac{d\langle\bm x\rangle_t}{dt}
 =\langle\bm u\rangle_t\\
 &=\mu\langle\bm F_{\rm net}\rangle_t
 =\mu\langle\bm F_{\rm ext}\rangle_t.
\end{align*}
These identities hold at every time, including during relaxation and under
time-dependent driving.

\subsection{Entropy production rate}
\label{subsec:SM-epr}

For isothermal overdamped diffusion, the EPR in physical entropy units
is~\cite{Seifert2012Stochastic,aghion_das_2026}
\begin{equation*}
 \dot S_i(t)=\frac{k_B}{D}\int d\bm x\,
 \frac{|\bm J(\bm x,t)|^2}{\rho(\bm x,t)}.
\end{equation*}
Using $\bm u=\bm J/\rho=\mu\bm F_{\rm net}$ and $D=\mu k_BT$ gives
\begin{align*}
 \dot S_i(t)
 &=\frac{k_B}{D}\int d\bm x\,\rho(\bm x,t)
       |\bm u(\bm x,t)|^2\\
 &=\frac{k_B\mu^2}{D}
       \left\langle|\bm F_{\rm
net}|^2\right\rangle_t=\frac{\mu}{T}\left\langle|\bm F_{\rm
net}|^2\right\rangle_t.
\end{align*}
We use the net force variance defined as follows:
\begin{align*}
 \operatorname{Var}(\bm F_{\rm net})_t
 &=\left\langle
 \left|\bm F_{\rm net}-\langle\bm F_{\rm net}\rangle_t\right|^2
 \right\rangle_t\\
 &=\left\langle|\bm F_{\rm net}|^2\right\rangle_t
   -\left|\langle\bm F_{\rm net}\rangle_t\right|^2.
\end{align*}
Consequently, using $\bm v(t)=\mu\langle\bm F_{\rm net}\rangle_t$ from the
preceding subsection,
\begin{align}
 \dot S_i(t)
 &=\frac{\mu}{T}\left[
 \left|\langle\bm F_{\rm net}\rangle_t\right|^2
 +\operatorname{Var}(\bm F_{\rm net})_t\right]\nonumber\\
 &=\frac{|\bm v(t)|^2}{\mu T}
 +\frac{\mu}{T}\operatorname{Var}(\bm F_{\rm net})_t.
\label{eq:SM-epr}
\end{align}
This is the exact mean-transport and fluctuation decomposition in
Eq.~\eqref{eq:epr-transport-variance}, valid at every time without assuming
a steady state. At prescribed $\bm v(t)$, the first contribution is fixed,
so minimizing the EPR is equivalent to minimizing the net force variance.

\section{Orthogonality and correlation-variance theorem at NESS}
\label{sec:ss-orthogonality}
This section derives the NESS orthogonality and force-fluctuation
locking underlying the correlation--variance theorem in the main text.
We use the force decomposition and boundary conditions of
Sec.~\ref{sec:SM-mean-current} to relate the fluctuations of the net force
and the information-theoretic force at nonequilibrium steady state (NESS).

The system entropy is
\begin{equation*}
 S_{\rm sys}(t) = -k_B\int d\bm
x\,\rho\ln\rho.
\end{equation*}
 Its time derivative is
\begin{align*}
 \dot S_{\rm
sys}(t) &= -k_B\int d\bm x\,(\partial_t\rho)\ln\rho = k_B\int d\bm
x\,(\bm\nabla\cdot\bm J)\ln\rho\\
&= -k_B\int d\bm x\, \bm
J\cdot\bm\nabla\ln\rho.
\end{align*}
 Using
\begin{equation*}
 \bm\nabla\ln\rho =
-\frac{\bm F_{\rm info}}{k_B T}
\end{equation*}
 and $\bm J=\mu\rho\bm F_{\rm
net}$ gives the system entropy rate in terms of the average scalar product of
the two forces, $\bm F_{\rm net}$ and $\bm F_{\rm info}$:
\begin{equation}
 \dot S_{\rm sys}(t) = \frac{\mu}{T} \left\langle
\bm F_{\rm net}\cdot\bm F_{\rm info} \right\rangle_t.  \label{eq:Sdot-force}
\end{equation}

Since $\langle\bm F_{\rm info}\rangle_t=0$
(Sec.~\ref{sec:SM-mean-current}), the information-theoretic force variance
is the second moment,
\begin{equation*}
 {\rm Var}(\bm F_{\rm info})_t =
\left\langle|\bm F_{\rm info}|^2\right\rangle_t = (k_B T)^2 \mathcal
I[\rho(t)],
\end{equation*}
 with
\begin{equation*}
\mathcal I[\rho(t)] = \int d\bm x\, \rho(\bm x,t)\, \bigl|\bm\nabla\ln\rho(\bm
x,t)\bigr|^2,
\end{equation*}
where $\mathcal I[\rho(t)]$ is the spatial Fisher information of the
instantaneous density $\rho(\bm x,t)$~\cite{Nicholson2020TimeInformation}.

 It follows that
\begin{align*}
 \left\langle \bm
F_{\rm net}\cdot\bm F_{\rm info} \right\rangle_t &= \left\langle \Delta\bm
F_{\rm net}\cdot \Delta\bm F_{\rm info} \right\rangle_t\\
&= {\rm
Cov}(\bm F_{\rm net},\bm F_{\rm info})_t,
\end{align*}
 where
\begin{align*}
\Delta\bm F_{\rm net}(t) &= \bm F_{\rm net} - \left\langle\bm
F_{\rm net}\right\rangle_t, \nonumber \\
\Delta\bm F_{\rm info}(t) &= \bm F_{\rm info} - \left\langle\bm
F_{\rm info}\right\rangle_t.
\end{align*}
 Equation~\eqref{eq:Sdot-force} can
therefore be written as
\begin{equation}
 {\rm Cov}(\bm F_{\rm net},\bm F_{\rm
info})_t= \frac{T}{\mu}\dot S_{\rm sys}(t).  \label{eq:general-cov-relation}
\end{equation}

At NESS, $\dot S_{\rm sys}^{\rm ss}=0$, and
Eq.~\eqref{eq:general-cov-relation} reduces to the orthogonality condition
\begin{equation}
 \left\langle \Delta\bm F_{\rm net}\cdot \Delta\bm F_{\rm info}
\right\rangle_{\rm ss} = 0.  \label{eq:ss-orthogonality}
\end{equation}
 Thus, at NESS, the fluctuations of the net force are orthogonal, in the
$\rho$-weighted force-space inner product, to those of the information-theoretic
force.

For the two-force decomposition,
\begin{equation*}
 \Delta\bm F_{\rm net, ss}
= \Delta\bm F_{\rm ext, ss} + \Delta\bm F_{\rm info, ss}.
\end{equation*}
 Substitution into Eq.~\eqref{eq:ss-orthogonality} gives
\begin{equation*}
 {\rm Cov}(\bm F_{\rm ext},\bm F_{\rm info})_{\rm ss} + {\rm
Var}(\bm F_{\rm info})_{\rm ss} = 0,
\end{equation*}
 or
\begin{equation}
 {\rm
 Cov}(\bm F_{\rm ext},\bm F_{\rm info})_{\rm ss} = -{\rm Var}(\bm F_{\rm
info})_{\rm ss}.  \label{eq:SM-ss-cov-lock}
\end{equation}
For finite, nonzero force-sector variances, the centered force-correlation
coefficient is defined as
\begin{equation*}
r(t)
=
\frac{
{\rm Cov}(\bm F_{\rm ext},\bm F_{\rm info})_t
}{
\sqrt{
{\rm Var}(\bm F_{\rm ext})_t
{\rm Var}(\bm F_{\rm info})_t
}
},
\end{equation*}
and is therefore constrained at NESS by
\begin{equation}
r_{\rm ss}
=
-\sqrt{
\frac{
{\rm Var}(\bm F_{\rm info})_{\rm ss}
}{
{\rm Var}(\bm F_{\rm ext})_{\rm ss}
}
}.
\label{eq:ss-r-lock}
\end{equation}
Equation~\eqref{eq:ss-r-lock} is the variance-ratio form of the main-text
theorem, Eq.~\eqref{eq:corr-variance-constraint}: the correlation coefficient
$r_{\rm ss}$ and the force-fluctuation magnitudes are not independent at NESS.

Equation~\eqref{eq:SM-ss-cov-lock} also gives a direct expression for the net
force variance:
\begin{align}
 {\rm Var}(\bm F_{\rm net})_{\rm ss} &=
{\rm Var}(\bm F_{\rm ext})_{\rm ss} + {\rm Var}(\bm F_{\rm info})_{\rm ss}
\nonumber \\
&+
2\,{\rm Cov}(\bm F_{\rm ext},\bm F_{\rm info})_{\rm ss} \nonumber\\ &= {\rm
Var}(\bm F_{\rm ext})_{\rm ss} - {\rm Var}(\bm F_{\rm info})_{\rm ss}.
\label{eq:ss-net-variance}
\end{align}
 Since ${\rm Var}(\bm F_{\rm net})_{\rm
ss}\geq0$, the NESS orthogonality condition further implies
\begin{equation*}
 {\rm Var}(\bm F_{\rm ext})_{\rm ss} \geq {\rm Var}(\bm F_{\rm
info})_{\rm ss}.
\end{equation*}

We consider the case ${\rm Var}(\bm F_{\rm net})_{\rm ss}=0$, which corresponds
to complete cancellation of the fluctuation contribution to $\dot S_i$
in Eq.~\eqref{eq:SM-epr}. In this case, from
Eq.~\eqref{eq:ss-net-variance}, we find that
\begin{equation*}
 {\rm Var}(\bm
F_{\rm ext})_{\rm ss} = {\rm Var}(\bm F_{\rm info})_{\rm ss}.
\end{equation*}
 Together with
Eq.~\eqref{eq:ss-r-lock}, variance matching at NESS gives
\begin{equation*}
 r_{\rm ss}=-1,
\end{equation*}
which means perfect anti-correlation between $(\bm F_{\rm ext})_{\rm
ss}$ and $(\bm F_{\rm info})_{\rm
ss}$.

 Conversely, Eq.~\eqref{eq:ss-r-lock} shows
that $r_{\rm ss}=-1$  requires
\begin{align*}
{\rm Var}(\bm F_{\rm ext})_{\rm
ss}={\rm Var}(\bm F_{\rm info})_{\rm ss}
\end{align*}
and therefore, through
Eq.~\eqref{eq:ss-net-variance}, ${\rm Var}(\bm F_{\rm net})_{\rm ss}=0$.  Thus,
at NESS,
\begin{equation}
\begin{aligned}
 r_{\rm ss}=-1
 &\ \Longleftrightarrow\ {\rm Var}(\bm F_{\rm ext})_{\rm ss}
     ={\rm Var}(\bm F_{\rm info})_{\rm ss}\\
 &\ \Longleftrightarrow\ {\rm Var}(\bm F_{\rm net})_{\rm ss}=0.
 \label{eq:r_va_equiv}
\end{aligned}
\end{equation}

More generally, the orthogonality and locking relations above hold whenever
the system entropy is constant, $\dot S_{\rm sys}(t)=0$, even if the density
is time dependent [Eq.~\eqref{eq:general-cov-relation}].

At NESS, Eq.~\eqref{eq:r_va_equiv} therefore holds. Away from NESS,
$\dot S_{\rm sys}(t)$ can be nonzero, so orthogonality is
no longer guaranteed [Eq.~\eqref{eq:general-cov-relation}].
Consequently, $r(t)=-1$ during a
transient state implies perfect anti-alignment of the force fluctuations but
does not,
by itself, imply variance matching or ${\rm Var}(\bm F_{\rm net})_t=0$.

\section{One-dimensional tilted biharmonic
ratchet} \label{sec:SM-ratchet}

This section provides the current, density, and force-statistics
calculations supporting Example I in the main text, beginning with the
definition of the mean transport current in a periodic system.

\subsection{Periodic potential and mean transport current}
\label{subsec:SM-periodic-current}

\begin{figure}[!htbp]
\centering
\includegraphics[width=\columnwidth]{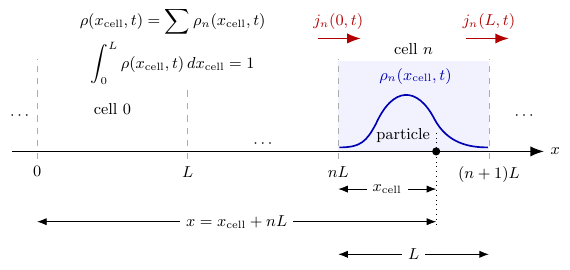}
\caption{Wrapped coordinate $x_{\rm cell}(t)$ and unwrapped position $x(t)$
related by Eq.~\eqref{eq:SM-unwrapped-position} in a
periodic system. The density $\rho_n(x_{\rm cell},t)$ describes cell $n$, with
boundary
currents satisfying $j_n(L,t)=j_{n+1}(0,t)$.}
\label{fig:SM-periodic-cells}
\end{figure}

For a one-dimensional periodic potential $U(x+L)=U(x)$ with spatial period
$L$, the transport current
must be distinguished from changes in the mean position within a single
cell, see Ref.~\cite{Reimann2002BrownianMotors}. We write the unwrapped
particle position as
\begin{align}
 x(t)&=x_{\rm cell}(t)+n(t)L,
 \label{eq:SM-unwrapped-position}\\
 x_{\rm cell}(t)&\in[0,L),\qquad n(t)\in\mathbb Z.
 \notag
\end{align}
where $x_{\rm cell}$ is the wrapped coordinate and $n$ counts the occupied cell
(Fig.~\ref{fig:SM-periodic-cells}).

We denote by $\rho_n(x_{\rm cell},t)\,dx_{\rm cell}$ the probability of
finding the particle in
cell $n$ at a within-cell position between $x_{\rm cell}$ and $x_{\rm
cell}+dx_{\rm cell}$. Then
\begin{equation}
 p_n(t)=\int_0^L dx_{\rm cell}\,\rho_n(x_{\rm cell},t)
 \label{eq:SM-cell-probability}
\end{equation}
is the probability of occupying that cell. Summing out the cell index gives
the reduced density and its normalization:
\begin{gather}
 \rho(x_{\rm cell},t)=\sum_n\rho_n(x_{\rm cell},t),
 \label{eq:SM-reduced-density}\\
 \int_0^L dx_{\rm cell}\,\rho(x_{\rm cell},t)=\sum_n p_n(t)=1.
 \label{eq:SM-cell-normalization}
\end{gather}
The normalization in Eq.~\eqref{eq:SM-cell-normalization} follows by
integrating Eq.~\eqref{eq:SM-reduced-density} and using
Eq.~\eqref{eq:SM-cell-probability}.
The joint ensemble average of any observable $A(x_{\rm cell},n,t)$ is
\begin{equation}
 \langle A\rangle_t
 =\sum_n\int_0^L dx_{\rm cell}\,A(x_{\rm cell},n,t)\rho_n(x_{\rm cell},t).
 \label{eq:SM-joint-average}
\end{equation}
For an observable $A(x_{\rm cell},t)$ independent of $n$,
Eq.~\eqref{eq:SM-reduced-density} reduces Eq.~\eqref{eq:SM-joint-average} to
\begin{equation}
 \langle A\rangle_t=\int_0^L dx_{\rm cell}\,
 A(x_{\rm cell},t)\rho(x_{\rm cell},t).
 \label{eq:SM-within-cell-average}
\end{equation}
Applying Eqs.~\eqref{eq:SM-unwrapped-position}
and~\eqref{eq:SM-joint-average} to the position gives
\begin{align}
 \langle x\rangle_t
 &=\sum_n\int_0^L dx_{\rm cell}\,(x_{\rm cell}+nL)\rho_n(x_{\rm cell},t)
 \notag\\
 &=\langle x_{\rm cell}\rangle_t+L\langle n\rangle_t,
 \label{eq:SM-split-mean}
\end{align}
where Eqs.~\eqref{eq:SM-joint-average},
\eqref{eq:SM-within-cell-average},
and~\eqref{eq:SM-cell-probability} give
\begin{align}
 \langle x_{\rm cell}\rangle_t
 &=\int_0^L dx_{\rm cell}\,x_{\rm cell}\rho(x_{\rm cell},t),
 \label{eq:SM-cell-mean}\\
 \langle n\rangle_t&=\sum_n n p_n(t).
 \label{eq:SM-index-mean}
\end{align}

The cell currents obey
\begin{align}
 \partial_t\rho_n&=-\partial_{x_{\rm cell}}j_n,
 \label{eq:SM-cell-continuity}\\
 j_n(L,t)&=j_{n+1}(0,t).
 \label{eq:SM-cell-current-matching}
\end{align}
Defining the reduced current by
\begin{equation}
 J(x_{\rm cell},t)=\sum_n j_n(x_{\rm cell},t),
 \label{eq:SM-reduced-current}
\end{equation}
and summing Eqs.~\eqref{eq:SM-cell-continuity}
and~\eqref{eq:SM-cell-current-matching} over $n$ gives
\begin{align}
 \partial_t\rho&=-\partial_{x_{\rm cell}}J,
 \label{eq:SM-reduced-continuity}\\
 J(L,t)&=J(0,t).
 \label{eq:SM-current-periodicity}
\end{align}
The reduced density is also periodic: adjacent cell densities match at
the common boundary, and summing this matching condition using
Eq.~\eqref{eq:SM-reduced-density} yields
\begin{align}
 \rho_n(L,t)&=\rho_{n+1}(0,t),
 \notag\\
 \rho(L,t)&=\rho(0,t).
 \label{eq:SM-density-periodicity}
\end{align}
Differentiating Eq.~\eqref{eq:SM-cell-mean}, substituting
Eq.~\eqref{eq:SM-reduced-continuity}, and integrating by parts gives
\begin{align}
 \frac{d\langle x_{\rm cell}\rangle_t}{dt}
 &=-\int_0^L dx_{\rm cell}\,x_{\rm cell}\,\partial_{x_{\rm cell}}J(x_{\rm
cell},t)
 \notag\\
 &=\int_0^L dx_{\rm cell}\,J(x_{\rm cell},t)-LJ(L,t).
 \label{eq:SM-cell-mean-rate}
\end{align}
Similarly, integrating Eq.~\eqref{eq:SM-cell-continuity} over one cell
and using Eq.~\eqref{eq:SM-cell-probability} gives
\begin{equation}
 \dot p_n(t)=j_n(0,t)-j_n(L,t).
 \label{eq:SM-cell-probability-rate}
\end{equation}
Differentiating Eq.~\eqref{eq:SM-index-mean}, substituting
Eq.~\eqref{eq:SM-cell-probability-rate}, and then using
Eq.~\eqref{eq:SM-cell-current-matching} gives
\begin{align}
 \frac{d\langle n\rangle_t}{dt}
 &=\sum_n n\,[j_n(0,t)-j_n(L,t)]
 \notag\\
 &=\sum_n n j_n(0,t)-\sum_n n j_{n+1}(0,t)
 \notag\\
 &=\sum_n j_n(0,t)=J(0,t).
 \label{eq:SM-index-mean-rate}
\end{align}
The last step relabels the summation index as $m=n+1$ in the second sum,
so that
$\sum_n n j_{n+1}(0,t)=\sum_m(m-1)j_m(0,t)$, and uses
Eq.~\eqref{eq:SM-reduced-current}.
We assume that the required sums, moments, and boundary terms converge.
Differentiating Eq.~\eqref{eq:SM-split-mean} and inserting
Eqs.~\eqref{eq:SM-cell-mean-rate} and~\eqref{eq:SM-index-mean-rate} gives
\begin{align}
 v(t)
 &=\frac{d\langle x\rangle_t}{dt}
 =\frac{d\langle x_{\rm cell}\rangle_t}{dt}+L\frac{d\langle n\rangle_t}{dt}
 \notag\\
 &=\int_0^L dx_{\rm cell}\,J(x_{\rm cell},t)-LJ(L,t)+LJ(0,t)
 \notag\\
 &=\int_0^L dx_{\rm cell}\,J(x_{\rm cell},t).
 \label{eq:SM-periodic-current}
\end{align}
The boundary terms cancel by Eq.~\eqref{eq:SM-current-periodicity}.
Thus $v(t)$ is the mean particle current $\langle u\rangle_t$, with
$u(x_{\rm cell},t)=J(x_{\rm cell},t)/\rho(x_{\rm cell},t)$, not the derivative
of the wrapped mean alone.
Equation~\eqref{eq:SM-periodic-current} establishes the unwrapped-position
meaning of the transport current constrained in main-text
Eq.~\eqref{eq:two-force-fixed-transport-optimization}.
All fields in the following force expressions are evaluated at
$(x_{\rm cell},t)$ unless otherwise indicated.
For constant $\mu$ and $D=\mu k_BT$, and a periodic total external force
$F_{\rm ext}(x_{\rm cell}+L,t)=F_{\rm ext}(x_{\rm cell},t)$, the cell currents
are
\begin{equation}
 j_n=\mu F_{\rm ext}\rho_n-D\,\partial_{x_{\rm cell}}\rho_n.
 \label{eq:SM-cell-force-current}
\end{equation}
Summing Eq.~\eqref{eq:SM-cell-force-current} over $n$ and using
Eqs.~\eqref{eq:SM-reduced-density} and~\eqref{eq:SM-reduced-current} gives
\begin{align}
 J&=\mu F_{\rm ext}\rho-D\,\partial_{x_{\rm cell}}\rho
 \label{eq:SM-reduced-force-current}\\
  &=\mu\rho(F_{\rm ext}+F_{\rm info})
   =\mu\rho F_{\rm net},
 \label{eq:SM-periodic-net-current}
\end{align}
where the information-theoretic force is defined using the reduced density,
\begin{equation}
 F_{\rm info}(x_{\rm cell},t)
 =-k_BT\,\partial_{x_{\rm cell}}\ln\rho(x_{\rm cell},t).
 \label{eq:SM-periodic-info-force}
\end{equation}
Using Eqs.~\eqref{eq:SM-within-cell-average}
and~\eqref{eq:SM-periodic-info-force}, its mean is
\begin{align}
 \langle F_{\rm info}\rangle_t
 &=-k_BT\int_0^L dx_{\rm cell}\,\partial_{x_{\rm cell}}\rho(x_{\rm cell},t)
 \notag\\
 &=-k_BT[\rho(L,t)-\rho(0,t)]=0.
 \label{eq:SM-periodic-info-mean}
\end{align}
The last equality follows from Eq.~\eqref{eq:SM-density-periodicity}.
Combining Eqs.~\eqref{eq:SM-periodic-current},
\eqref{eq:SM-periodic-net-current}, and~\eqref{eq:SM-periodic-info-mean}
therefore gives
\begin{align}
 v(t)&=\frac{d\langle x\rangle_t}{dt}
      =\langle u\rangle_t
      \notag\\
      &=\mu\langle F_{\rm net}\rangle_t
      =\mu\langle F_{\rm ext}\rangle_t.
      \label{eq:SM-periodic-mean-force}
\end{align}
These identities hold at every time and do not require a steady state.
Equation~\eqref{eq:SM-periodic-mean-force} supplies the force--current
relation used in the main-text EPR decomposition,
Eq.~\eqref{eq:epr-transport-variance}, for the periodic ratchet.

At NESS, $\partial_t\rho_{\rm ss}=0$ implies
\begin{align}
 \left.\frac{d\langle x_{\rm cell}\rangle_t}{dt}\right|_{\rm ss}&=0,
 \label{eq:SM-steady-cell-mean}\\
 \partial_{x_{\rm cell}}J_{\rm ss}&=0.
 \notag
\end{align}
The first equality follows from Eq.~\eqref{eq:SM-cell-mean} and the second
from Eq.~\eqref{eq:SM-reduced-continuity}. Thus
Eq.~\eqref{eq:SM-periodic-current}, or equivalently
Eqs.~\eqref{eq:SM-split-mean}, \eqref{eq:SM-index-mean-rate},
and~\eqref{eq:SM-steady-cell-mean}, gives
\begin{equation}
 v_{\rm ss}
 =\left.\frac{d\langle x\rangle_t}{dt}\right|_{\rm ss}
 =L\left.\frac{d\langle n\rangle_t}{dt}\right|_{\rm ss}
 =LJ_{\rm ss}.
 \label{eq:ratchet-velocity}
\end{equation}
For a static periodic potential without bias, the reduced density relaxes
to equilibrium, with $J_{\rm ss}=0$ and
$\langle F_{\rm ext}\rangle_{\rm ss}=0$, irrespective of potential asymmetry.

\subsection{Tilted biharmonic ratchet}
\label{subsec:SM-tilted-ratchet}

This subsection specifies the model used in Example I of the main text,
and derives the NESS current and density~\cite{HanggiMarchesoni2009,
Evstigneev2009} needed for its fixed current
optimization. The periodic potential is the one in
Eq.~\eqref{eq:main-ratchet-potential} in the main text,
\begin{align}
 U(x) = A(a,\phi) \left[ \sin\left(\frac{2\pi
x}{L}\right) - a\sin\left(\frac{4\pi x}{L}+\phi\right) \right],
\label{eq:sm-ratchet-potential}
\end{align}
 with $U(x+L)=U(x)$.  The parameters
$a$ and $\phi$ determine the shape and spatial asymmetry of the potential.  The
normalization
factor $A(a,\phi)$ is chosen such that the barrier height
\begin{equation}
 \Delta U=U_{\max}-U_{\min}
 \label{eq:SM-ratchet-barrier}
\end{equation}
 remains fixed as $(a,\phi)$ are varied.
Explicitly, defining
\begin{equation*}
 g(x;a,\phi) = \sin\left(\frac{2\pi
x}{L}\right) - a\sin\left(\frac{4\pi x}{L}+\phi\right),
\end{equation*}
we have $U=Ag$. For $A>0$, the extrema satisfy
$U_{\max}-U_{\min}=A(g_{\max}-g_{\min})$, so
Eq.~\eqref{eq:SM-ratchet-barrier} fixes
\begin{equation*}
 A(a,\phi) = \frac{\Delta U} { g_{\max}(a,\phi)-g_{\min}(a,\phi) }.
\end{equation*}
 We intend to minimize the EPR for a fixed transport current. This optimization
is performed by modifying
shape of the landscape determined by $(a,\phi)$ while keeping its overall
barrier height $\Delta U$ fixed.

The potential in Eq.~\eqref{eq:sm-ratchet-potential} and its force are
periodic in $x$ with spatial period $L$. The external force is
\begin{equation}
 F_{\rm ext}(x)=F_{\rm pot}(x)+f,
 \qquad F_{\rm pot}(x)=-\partial_x U(x),
 \label{eq:SM-ratchet-external-force}
\end{equation}
where $f$ is a constant bias added to prevent the system from equilibrating. The
information-theoretic force is determined
by the reduced NESS density $\rho_{\rm ss}(x)$, as in the preceding
subsection.
Here and below, $v$ denotes the steady mean transport current $v_{\rm ss}$,
while $J$ denotes the steady reduced probability current $J_{\rm ss}$.
The standard NESS current and density expressions for a tilted periodic
potential~\cite{Reimann2002BrownianMotors} follow from
Eq.~\eqref{eq:SM-reduced-force-current}. Substituting
Eq.~\eqref{eq:SM-ratchet-external-force} gives
\begin{equation}
 J=\mu[-U'(x)+f]\rho_{\rm ss}(x)-D\rho_{\rm ss}'(x).
 \label{eq:SM-ratchet-steady-current}
\end{equation}
We define $\beta=(k_BT)^{-1}$ and the dimensionless function
\begin{equation}
 \Psi(x)=\beta[U(x)-fx].
 \label{eq:SM-ratchet-integrating-factor}
\end{equation}
Since $D=\mu/\beta$, Eq.~\eqref{eq:SM-ratchet-steady-current} becomes
\begin{align}
 \rho_{\rm ss}'(x)+\Psi'(x)\rho_{\rm ss}(x)&=-\frac{J}{D},
  \nonumber
 \end{align}
 which means
 \begin{align}
 \frac{d}{dx}\left[e^{\Psi(x)}\rho_{\rm ss}(x)\right]&=-\frac{J}{D}e^{\Psi(x)}.
 \label{eq:SM-ratchet-integrating-factor-ode}
\end{align}
Equation~\eqref{eq:SM-ratchet-integrating-factor-ode} multiplies the previous by
$e^{\Psi(x)}$. Periodicity gives
$\rho_{\rm ss}(x+L)=\rho_{\rm ss}(x)$, whereas
Eq.~\eqref{eq:SM-ratchet-integrating-factor} gives
$\Psi(x+L)=\Psi(x)-\beta fL$. Integrating
Eq.~\eqref{eq:SM-ratchet-integrating-factor-ode} from $x$ to $x+L$
therefore yields
\begin{equation}
\begin{aligned}
 &e^{\Psi(x)}\rho_{\rm ss}(x)\left(e^{-\beta fL}-1\right)\\
 &\qquad=-\frac{J}{D}\int_x^{x+L}dy\,e^{\Psi(y)}.
\end{aligned}
 \label{eq:SM-ratchet-integrated-current}
\end{equation}
Solving Eq.~\eqref{eq:SM-ratchet-integrated-current} for the density gives
\begin{equation}
 \rho_{\rm ss}(x)=\frac{J}{D}
 \frac{e^{-\beta[U(x)-fx]}}{1-e^{-\beta fL}}
 \int_x^{x+L}dy\,e^{\beta[U(y)-fy]}.
 \label{eq:SM-ratchet-density}
\end{equation}
Normalizing Eq.~\eqref{eq:SM-ratchet-density} over one spatial period, as
in Eq.~\eqref{eq:SM-cell-normalization}, fixes the current:
\begin{equation}
 J = \frac{D\left(1-e^{-\beta fL}\right)}
 {\displaystyle\int_0^L dx\,e^{-\beta[U(x)-fx]}
  \int_x^{x+L}dy\,e^{\beta[U(y)-fy]}}.
 \label{eq:ratchet-current-exact}
\end{equation}
Equations~\eqref{eq:ratchet-velocity}
and~\eqref{eq:ratchet-current-exact} therefore determine
$v(a,\phi,f)=LJ(a,\phi,f)$ for each shape and bias.
At $f=0$, Eqs.~\eqref{eq:SM-ratchet-density}
and~\eqref{eq:ratchet-current-exact} are understood by continuity:
\begin{equation*}
 J=0,\qquad
 \rho_{\rm ss}(x)=\frac{e^{-\beta U(x)}}
 {\displaystyle\int_0^L dy\,e^{-\beta U(y)}},
\end{equation*}
as it should.

All force moments in the following subsection are evaluated over one spatial
period using this
normalized reduced density.

Finally, applying Eq.~\eqref{eq:SM-periodic-mean-force} at NESS and using
Eq.~\eqref{eq:SM-ratchet-external-force} gives
\begin{equation}
 \langle F_{\rm pot}\rangle_{\rm ss}=\frac{v}{\mu}-f.
 \label{eq:SM-ratchet-mean-potential-force}
\end{equation}

\subsection{Force variances and covariance}
\label{subsec:SM-ratchet-force-moments}

This subsection evaluates the force statistics underlying
Fig.~\ref{fig:ratchet-epr}(b)
and the constrained optimization in Example I of the main text. We use
the reduced density in Eq.~\eqref{eq:SM-ratchet-density}, with all averages
taken over one spatial period.

Writing $\Delta F_{\rm ext}=F_{\rm ext}-\langle F_{\rm ext}\rangle_{\rm ss}$,
the
constant bias in Eq.~\eqref{eq:SM-ratchet-external-force} cancels on
centering. Thus
\begin{align}
 \Delta F_{\rm ext}=F_{\rm pot}+f-\langle F_{\rm pot}+f\rangle_{\rm ss} =\Delta
F_{\rm pot},
 \label{eq:SM-ratchet-centered-force-equality}
 \end{align}
 and
 \begin{align*}
 \Delta F_{\rm net}&=\Delta F_{\rm pot}+\Delta F_{\rm info}.
\end{align*}
Equation~\eqref{eq:SM-ratchet-centered-force-equality} implies
\begin{align}
 {\rm Var}(F_{\rm ext})_{\rm ss}&={\rm Var}(F_{\rm pot})_{\rm ss},
 \label{eq:SM-ratchet-variance-shift}\\
 {\rm Cov}(F_{\rm ext},F_{\rm info})_{\rm ss}
 &={\rm Cov}(F_{\rm pot},F_{\rm info})_{\rm ss}.
 \label{eq:SM-ratchet-covariance-shift}
\end{align}

Using Eq.~\eqref{eq:SM-ratchet-mean-potential-force} for the first moment
and Eq.~\eqref{eq:SM-ratchet-external-force} for $F_{\rm pot}$ gives
\begin{align}
 {\rm Var}(F_{\rm pot})_{\rm ss}
 &= \langle F_{\rm pot}^2\rangle_{\rm ss}
    -\langle F_{\rm pot}\rangle_{\rm ss}^2
 \notag\\
 &= \int_0^L dx\,\rho_{\rm ss}(x)\left[\partial_x U(x)\right]^2
    -\left(\frac{v}{\mu}-f\right)^2.
 \label{eq:SM-ratchet-potential-variance}
\end{align}
Differentiating Eq.~\eqref{eq:sm-ratchet-potential}, with $q=2\pi/L$,
gives
\begin{equation}
 F_{\rm pot}(x) = -qA(a,\phi)
 \big[\cos(qx)-2a\cos(2qx+\phi)\big].
 \label{eq:SM-ratchet-potential-force}
\end{equation}
Substituting Eq.~\eqref{eq:SM-ratchet-potential-force} into
Eq.~\eqref{eq:SM-ratchet-potential-variance} yields
\begin{align*}
 {\rm Var}(F_{\rm pot})_{\rm ss}
 &= (qA)^2\left\langle
    \big[\cos(qx)-2a\cos(2qx+\phi)\big]^2\right\rangle_{\rm ss}\nonumber\\
 &\quad -\left(\frac{v}{\mu}-f\right)^2.
\end{align*}

The NESS form of Eq.~\eqref{eq:SM-periodic-info-force} is
\begin{equation}
 F_{\rm info}(x)=-k_BT\,\partial_x\ln\rho_{\rm ss}(x).
 \label{eq:SM-ratchet-info-force}
\end{equation}
Its mean vanishes by Eq.~\eqref{eq:SM-periodic-info-mean}. Substituting
Eq.~\eqref{eq:SM-ratchet-info-force} into its second moment therefore gives
\begin{align*}
 {\rm Var}(F_{\rm info})_{\rm ss}
 &=\langle F_{\rm info}^2\rangle_{\rm ss}
 \nonumber\\
 &= (k_B T)^2 \int_0^L dx\,\rho_{\rm ss}(x)
 \left[\partial_x\ln\rho_{\rm ss}(x)\right]^2.
\end{align*}
Since $\langle F_{\rm info}\rangle_{\rm ss}=0$, the covariance equals the
cross moment $\langle F_{\rm pot}F_{\rm info}\rangle_{\rm ss}$.
Substituting Eqs.~\eqref{eq:SM-ratchet-external-force}
and~\eqref{eq:SM-ratchet-info-force} then gives
\begin{align}
 {\rm Cov}(F_{\rm pot},F_{\rm info})_{\rm ss}
 &= \langle\Delta F_{\rm pot}\,\Delta F_{\rm info}\rangle_{\rm ss}
 \notag\\
 &=\langle F_{\rm pot}F_{\rm info}\rangle_{\rm ss}
 \notag\\
 &= k_B T\int_0^L dx\,U'(x)\partial_x\rho_{\rm ss}(x).
 \label{eq:SM-ratchet-covariance-gradient}
\end{align}
Periodicity of $U'(x)$ and $\rho_{\rm ss}(x)$ gives
\begin{equation}
 [U'(x)\rho_{\rm ss}(x)]_0^L=0.
 \label{eq:SM-ratchet-covariance-boundary}
\end{equation}
Integrating Eq.~\eqref{eq:SM-ratchet-covariance-gradient} by parts and
using Eq.~\eqref{eq:SM-ratchet-covariance-boundary} yields
\begin{align}
 {\rm Cov}(F_{\rm pot},F_{\rm info})_{\rm ss}
 &= -k_B T\int_0^L dx\,\rho_{\rm ss}(x)U''(x)
 \notag\\
 &= -k_B T\langle U''\rangle_{\rm ss}.
 \label{eq:SM-ratchet-covariance-curvature}
\end{align}
Differentiating Eq.~\eqref{eq:sm-ratchet-potential} twice gives
\begin{equation}
 U''(x)=-q^2A(a,\phi)\big[\sin(qx)-4a\sin(2qx+\phi)\big].
 \label{eq:SM-ratchet-potential-curvature}
\end{equation}
Inserting Eq.~\eqref{eq:SM-ratchet-potential-curvature} into
Eq.~\eqref{eq:SM-ratchet-covariance-curvature} gives
\begin{multline*}
 {\rm Cov}(F_{\rm pot},F_{\rm info})_{\rm ss}=k_B T\,q^2A(a,\phi)\\
 {}\times\big\langle\sin(qx)-4a\sin(2qx+\phi)\big\rangle_{\rm ss}.
\end{multline*}

The NESS relations derived in SM II apply here with $F_{\rm ext}$ replaced
by $F_{\rm pot}$, since the constant bias cancels upon centering
[Eqs.~\eqref{eq:SM-ratchet-variance-shift}
and~\eqref{eq:SM-ratchet-covariance-shift}]. In particular,
Eq.~\eqref{eq:SM-ss-cov-lock} gives
\begin{equation}
 {\rm Cov}(F_{\rm pot},F_{\rm info})_{\rm ss}
 =-{\rm Var}(F_{\rm info})_{\rm ss},
 \label{eq:SM-ratchet-covariance-lock}
\end{equation}
while Eq.~\eqref{eq:ss-net-variance} gives
\begin{equation}
 {\rm Var}(F_{\rm net})_{\rm ss}
 ={\rm Var}(F_{\rm pot})_{\rm ss}-{\rm Var}(F_{\rm info})_{\rm ss}.
 \label{eq:SM-ratchet-net-variance-lock}
\end{equation}

In the NESS, for finite, nonzero force-sector variances, the corresponding
normalized force correlation is
\begin{align*}
 r_{\rm ss} &= \frac{ {\rm Cov}(F_{\rm pot},F_{\rm info})_{\rm ss}
 }{\sqrt{{\rm Var}(F_{\rm pot})_{\rm ss}{\rm Var}(F_{\rm info})_{\rm ss}}}
 \\
 &=-\sqrt{\frac{{\rm Var}(F_{\rm info})_{\rm ss}}
                {{\rm Var}(F_{\rm pot})_{\rm ss}}},
 \qquad -1\leq r_{\rm ss}<0.
\end{align*}
The second line uses Eq.~\eqref{eq:SM-ratchet-covariance-lock}.
This is the correlation--variance theorem described in the main text,
Eq.~\eqref{eq:corr-variance-constraint}, with
${\rm Var}(F_{\rm pot})_{\rm ss}={\rm Var}(F_{\rm ext})_{\rm ss}$.
Thus $r_{\rm ss}$ is negative and reaches $-1$ precisely when the two
fluctuating force-sector
variances are matched.  Only in that perfectly anticorrelated case does
the net force variance vanish.

To get the EPR expression, we combine the force-based EPR of
Sec.~\ref{subsec:SM-epr} with
$J=\mu\rho_{\rm ss}F_{\rm net}$ from Eq.~\eqref{eq:SM-periodic-net-current}:
\begin{align}
 \dot S_i
 &=\frac{\mu}{T}\int_0^L dx\,\rho_{\rm ss}(x)F_{\rm net}(x)^2
 \notag\\
 &=\frac{J}{T}\int_0^L dx\,F_{\rm net}(x).
 \label{eq:SM-ratchet-epr-current}
\end{align}
Using the force decomposition (as discussed in the main text) $F_{\rm
net}=F_{\rm ext}+F_{\rm info}$ together with
Eqs.~\eqref{eq:SM-ratchet-external-force}
and~\eqref{eq:SM-ratchet-info-force}, the force integral is
\begin{equation}
\begin{aligned}
 \int_0^L dx\,F_{\rm net}(x)
 &=fL-[U(x)]_0^L-k_BT[\ln\rho_{\rm ss}(x)]_0^L=fL,
\end{aligned}
 \label{eq:SM-ratchet-integrated-net-force}
\end{equation}
where the boundary terms vanished by periodicity. Substituting
Eq.~\eqref{eq:SM-ratchet-integrated-net-force} into
Eq.~\eqref{eq:SM-ratchet-epr-current} and using
Eq.~\eqref{eq:ratchet-velocity} gives
\begin{equation}
 \dot S_i=\frac{fLJ}{T}=\frac{fv}{T}.
 \label{eq:SM-ratchet-epr-work}
\end{equation}
At prescribed $v=v_0$, Eq.~\eqref{eq:SM-epr} reads
\begin{equation}
 \dot S_i=\frac{v_0^2}{\mu T}
 +\frac{\mu}{T}{\rm Var}(F_{\rm net})_{\rm ss}.
 \label{eq:SM-ratchet-fixed-current-epr}
\end{equation}
Thus, minimizing Eq.~\eqref{eq:SM-ratchet-net-variance-lock} at fixed current
implements Eq.~\eqref{eq:two-force-fixed-transport-optimization} of the
main text; the force-sector statistics above resolve the mechanism shown
in Fig.~\ref{fig:ratchet-epr}(b). In other words, by deriving
Eq.~\eqref{eq:SM-ratchet-fixed-current-epr}, we have achieved our goal of
setting up the constraint optimization problem for the titled biharmonic
ratchet.

To perform the numerical optimization of Fig.~\ref{fig:ratchet-epr} in the main
text, we fix $L=1$, $\mu=1$, $k_B=T=1$, $\Delta U=4$, and $v_0=0.2$,
and scan $a\in[0,2]$ and $\phi\in[-\pi,\pi]$ on a $501\times501$ grid.
The reduced density is evaluated on $N=5000$ uniformly spaced points over
one spatial period, using numerical quadrature for the current and density
in Eqs.~\eqref{eq:ratchet-current-exact}
and~\eqref{eq:SM-ratchet-density}. For each trial shape $(a,\phi)$, Brent's
bracketed root solver (in Python) determines the bias $f$ from
$LJ(a,\phi,f)=v_0$.
The information-theoretic force in Eq.~\eqref{eq:SM-ratchet-info-force}
is computed from $\ln\rho_{\rm ss}$ using
periodic centered finite differences, and the same density is used for
all force moments by numerical quadrature. Starting from the lowest-EPR
grid point, a bounded Powell search minimizes
the fluctuation contribution in Eq.~\eqref{eq:SM-ratchet-fixed-current-epr},
$(\mu/T){\rm Var}(F_{\rm net})_{\rm ss}$, with $a\in[0,2]$ and the phase
varied within $\pm0.2$ radians of its grid value and wrapped modulo $2\pi$.
The bias is recomputed at every trial shape, so only $(a,\phi)$ are
independent optimization variables, while the mean-current contribution
$v_0^2/(\mu T)$ remains fixed.
The NESS EPR is evaluated independently using
Eq.~\eqref{eq:SM-ratchet-epr-work}, $\dot S_i=fv_0/T$,
providing a numerical check of the force-based mean--variance decomposition.

Finally, a sweep over nonzero prescribed currents finds
$\phi^*\approx0\pmod{2\pi}$, while $a^*$ and $f^*$ readjust. Here $\phi$ is
the relative phase of the second harmonic in
Eq.~\eqref{eq:sm-ratchet-potential}: $\phi=0$ denotes zero phase offset
in the chosen minus-sign convention. With a plus sign between the two
harmonics, the same optimal landscape would instead correspond to
$\phi^*\approx\pi$. At the optimized parameters, this configuration suppresses
geometric waste while the NESS density remains spatially nonuniform (see the
inset Fig.~\ref{fig:ratchet-epr}(b) in the main text).

\section{Two-dimensional periodically driven linear model}
\label{sec:2d-ou-optimization}

Here we derive the force moments and fixed current optimization used in
Example II and Fig.~\ref{fig:ou-contours} of the main text. We consider a
two-dimensional linear process with periodic
driving~\cite[Sec.~6.5]{Risken1989Fokker}. The model is analytically tractable
while retaining independent parameters that modify the organization of
force fluctuations at prescribed current.

The dynamics is
\begin{equation}
 \dot{\bm x} = \mu\left[-A\bm x+\bm f(t)\right]
+\sqrt{2D}\,\bm\eta(t), \qquad \bm x=(x_1,x_2)^T,
 \label{eq:SM-linear-dynamics}
\end{equation}
where $\bm\eta(t)$ is a vector of independent Gaussian white
noises and $D=\mu k_B T$.  We take
\begin{equation}
 A=
\begin{pmatrix}
 k & c_1\\
c_2 & k
\end{pmatrix}
, \qquad \bm f(t)=
\begin{pmatrix}
 f_0\cos(\omega t)\\ 0
\end{pmatrix}.
 \label{eq:SM-linear-drift-drive}
\end{equation}
Here $k$ is the restoring stiffness, $c_1$ and $c_2$ are the cross-couplings,
and $f_0$ and $\omega$ are the drive amplitude and angular frequency,
respectively.
For positive mobility, stability requires the eigenvalues of $A$ to have
positive real parts. For this real $2\times2$ matrix, the conditions are
$\operatorname{Tr}A=2k>0$ and $\det A>0$, or equivalently
\begin{equation}
 k>0, \qquad k^2-c_1c_2>0.
 \label{eq:SM-linear-stability}
\end{equation}

Writing $\bm m(t)=\langle\bm x\rangle_t$, averaging
Eq.~\eqref{eq:SM-linear-dynamics} gives
\begin{equation}
 \dot{\bm m}(t)=\mu[-A\bm m(t)+\bm f(t)].
 \label{eq:SM-linear-mean-equation}
\end{equation}
Subtracting Eq.~\eqref{eq:SM-linear-mean-equation} from the dynamics gives
the equation for $\Delta\bm x=\bm x-\bm m(t)$,
\begin{equation*}
 d_t\Delta\bm x=-\mu A\Delta\bm x+\sqrt{2D}\,\bm\eta(t).
\end{equation*}
Thus the additive drive affects the mean but drops out of the centered
dynamics. We define the $2\times2$ position covariance matrix
$\Sigma(t)$ and its elements $\Sigma_{ij}(t)$ by
\begin{equation*}
\begin{aligned}
 \Sigma(t)&:=\langle\Delta\bm x\,\Delta\bm x^T\rangle_t,\\
 \Sigma_{ij}(t)&=\langle\Delta x_i\Delta x_j\rangle_t,
 \qquad i,j=1,2.
\end{aligned}
\end{equation*}
Applying the It\^o product rule for stochastic differentials to each product
$\Delta x_i\Delta x_j$ and taking the ensemble average gives
\begin{equation*}
\begin{aligned}
 \dot\Sigma_{ij}(t)
 &=-\mu\sum_{\ell=1}^{2}A_{i\ell}\Sigma_{\ell
j}(t)-\mu\sum_{\ell=1}^{2}\Sigma_{i\ell}(t)A_{j\ell}
 +2D\,\delta_{ij}.
\end{aligned}
\end{equation*}
The first two terms arise from the drift of each centered coordinate;
the last is the It\^o correction from the independent noises, where
$\delta_{ij}$ is the Kronecker delta. In matrix form, this reads
\begin{equation}
 \dot\Sigma(t)=-\mu[A\Sigma(t)+\Sigma(t)A^T]+2D\,I,
 \label{eq:SM-linear-covariance-evolution}
\end{equation}
where $I$ is the $2\times2$ identity matrix and $2D\,I$ is the noise
contribution to the covariance rate.

Under Eq.~\eqref{eq:SM-linear-stability}, the covariance approaches a unique
time-independent matrix $\Sigma$ in the periodic NESS. Setting
$\dot\Sigma=0$ in Eq.~\eqref{eq:SM-linear-covariance-evolution} and using
$D=\mu k_BT$ gives the Lyapunov equation
\begin{equation}
A\Sigma+\Sigma A^T=2k_B T\,I.
 \label{eq:SM-linear-lyapunov}
\end{equation}
Using $\Sigma_{12}=\Sigma_{21}$, its independent component equations are
\begin{align}
 k\Sigma_{11}+c_1\Sigma_{12}&=k_BT,
 \label{eq:SM-linear-lyapunov-11}\\
 k\Sigma_{22}+c_2\Sigma_{12}&=k_BT,
 \label{eq:SM-linear-lyapunov-22}\\
 2k\Sigma_{12}+c_1\Sigma_{22}+c_2\Sigma_{11}&=0.
 \label{eq:SM-linear-lyapunov-12}
\end{align}
Eliminating $\Sigma_{11}$ and $\Sigma_{22}$ from
Eq.~\eqref{eq:SM-linear-lyapunov-12} using
Eqs.~\eqref{eq:SM-linear-lyapunov-11}
and~\eqref{eq:SM-linear-lyapunov-22} yields
\begin{equation*}
 2(k^2-c_1c_2)\Sigma_{12}=-k_BT(c_1+c_2).
\end{equation*}
Substituting this result back into the diagonal equations gives
\begin{align}
 \Sigma_{11}
 &=\frac{k_BT(2k^2+c_1^2-c_1c_2)}{2k(k^2-c_1c_2)},
 \label{eq:SM-linear-sigma-11}\\
 \Sigma_{12}=\Sigma_{21}
 &=-\frac{k_BT(c_1+c_2)}{2(k^2-c_1c_2)},
 \label{eq:SM-linear-sigma-12}\\
 \Sigma_{22}
 &=\frac{k_BT(2k^2+c_2^2-c_1c_2)}{2k(k^2-c_1c_2)}.
 \label{eq:SM-linear-sigma-22}
\end{align}
The periodic NESS density is Gaussian,
\begin{equation}
\begin{aligned}
 \rho(\bm x,t)&=\frac{1}{2\pi\sqrt{\det\Sigma}}
 \exp\left[-\tfrac12\Delta\bm x^T\Sigma^{-1}\Delta\bm x\right],\\
 \Delta\bm x&=\bm x-\bm m(t),
\end{aligned}
 \label{eq:SM-linear-gaussian-density}
\end{equation}
Its centered fluctuations are fully encoded by $\Sigma$. Although the
density depends on time through its oscillating mean, its shape and hence
its system entropy are time independent:
\begin{equation*}
 \dot S_{\rm sys}(t)=0.
\end{equation*}
This holds at every phase of the cycle, so the zero-entropy-rate relation
in Eq.~\eqref{eq:general-cov-relation} applies throughout the periodic state.

\subsection{Force decomposition and covariance}

The external force is the sum of the linear restoring force and the
deterministic drive,
\begin{equation}
\begin{aligned}
 \bm F_{\rm lin}(\bm x)&=-A\bm x, \qquad
 \bm F_{\rm drv}(t)=\bm f(t),\\
 \bm F_{\rm ext}(\bm x,t)&=\bm F_{\rm lin}(\bm x)+\bm F_{\rm drv}(t).
\end{aligned}
 \label{eq:SM-linear-external-force}
\end{equation}
Differentiating the logarithm of
Eq.~\eqref{eq:SM-linear-gaussian-density} gives
$\bm\nabla\ln\rho=-\Sigma^{-1}\Delta\bm x$. Thus the
information-theoretic force is
\begin{equation}
 \bm F_{\rm info}(\bm x,t)
 =-k_BT\bm\nabla\ln\rho=k_BT\Sigma^{-1}\Delta\bm x.
 \label{eq:SM-linear-information-force}
\end{equation}
Using Eqs.~\eqref{eq:SM-linear-mean-equation},
\eqref{eq:SM-linear-external-force}, and
\eqref{eq:SM-linear-information-force}, the mean forces satisfy
\begin{equation}
\begin{aligned}
 \langle\bm F_{\rm net}\rangle_t
 &=\langle\bm F_{\rm ext}\rangle_t=-A\bm m(t)+\bm f(t)=\dot{\bm m}(t)/\mu.
\end{aligned}
 \label{eq:SM-linear-mean-force}
\end{equation}
Subtracting the mean forces gives the centered fluctuations
\begin{equation}
 \Delta\bm F_{\rm ext}=-A\Delta\bm x, \qquad
 \Delta\bm F_{\rm info}=k_BT\Sigma^{-1}\Delta\bm x.
 \label{eq:SM-linear-centered-forces}
\end{equation}
The deterministic drive has zero centered fluctuations at fixed phase, so
$\Delta\bm F_{\rm ext}=\Delta\bm F_{\rm lin}$.

All force moments below are ensemble averages at a fixed protocol phase.
The subscript ${\rm ss}$ of all forces denotes the periodic NESS, in which these
centered moments are phase independent. For a fixed matrix $B$, the
identity $\langle\Delta x_i\Delta x_j\rangle_t=\Sigma_{ij}$ implies
\begin{equation}
 \langle\Delta\bm x^T B\Delta\bm x\rangle_t
 =\sum_{i,j}B_{ij}\Sigma_{ij}=\operatorname{Tr}(B\Sigma),
 \label{eq:SM-linear-quadratic-average}
\end{equation}
where we used the symmetry of $\Sigma$.
Applying Eq.~\eqref{eq:SM-linear-quadratic-average} to
Eq.~\eqref{eq:SM-linear-centered-forces} gives
\begin{align}
 {\rm Var}(\bm F_{\rm ext})_{\rm ss}
 &=\operatorname{Tr}(A^T A\Sigma)
 =\operatorname{Tr}(A\Sigma A^T),
 \notag\\
 {\rm Var}(\bm F_{\rm info})_{\rm ss}
 &=(k_BT)^2\operatorname{Tr}(\Sigma^{-2}\Sigma)
 \notag\\
 &=(k_BT)^2\operatorname{Tr}(\Sigma^{-1}),
 \label{eq:SM-linear-information-trace}\\
 {\rm Cov}(\bm F_{\rm ext},\bm F_{\rm info})_{\rm ss}
 &=-k_BT\operatorname{Tr}(A^T\Sigma^{-1}\Sigma)
 \notag\\
 &=-k_BT\operatorname{Tr}(A)=-2k_BT\,k.
 \label{eq:SM-linear-cross-trace}
\end{align}
The external force trace can be evaluated componentwise as
\begin{equation}
\begin{aligned}
 \operatorname{Tr}(A\Sigma A^T)
 &=(k^2+c_2^2)\Sigma_{11}\\
 &\quad+2k(c_1+c_2)\Sigma_{12}
 +(k^2+c_1^2)\Sigma_{22}.
\end{aligned}
 \label{eq:SM-linear-external-trace-components}
\end{equation}
For the information-theoretic force, multiplying
Eq.~\eqref{eq:SM-linear-lyapunov} by $\Sigma^{-1}$ and taking the trace
gives, by cyclicity of the trace,
\begin{equation}
\begin{aligned}
 2k_BT\operatorname{Tr}(\Sigma^{-1})
 &=\operatorname{Tr}(\Sigma^{-1}A\Sigma+A^T)\\
 &=2\operatorname{Tr}(A)=4k.
\end{aligned}
 \label{eq:SM-linear-inverse-trace}
\end{equation}
Finally, the variance of the sum of the two forces is
\begin{equation}
\begin{aligned}
 {\rm Var}(\bm F_{\rm net})_{\rm ss}
 &={\rm Var}(\bm F_{\rm ext})_{\rm ss}
 +{\rm Var}(\bm F_{\rm info})_{\rm ss}\\
 &\quad+2\,{\rm Cov}(\bm F_{\rm ext},\bm F_{\rm info})_{\rm ss}.
\end{aligned}
 \label{eq:SM-linear-net-variance-sum}
\end{equation}
Substituting Eqs.~\eqref{eq:SM-linear-sigma-11}--\eqref{eq:SM-linear-sigma-22}
into Eq.~\eqref{eq:SM-linear-external-trace-components}, and using
Eqs.~\eqref{eq:SM-linear-information-trace},
\eqref{eq:SM-linear-cross-trace}, \eqref{eq:SM-linear-inverse-trace},
and~\eqref{eq:SM-linear-net-variance-sum}, yields the explicit force
moments used in the numerical optimization (used in example II in the main
text):
\begin{align}
 {\rm Var}(\bm F_{\rm ext})_{\rm ss}
 &=k_BT\left[2k+\frac{(c_1-c_2)^2}{2k}\right],
 \notag\\
 {\rm Var}(\bm F_{\rm info})_{\rm ss}&=2k\,k_BT,
 \label{eq:SM-linear-information-variance}\\
 {\rm Cov}(\bm F_{\rm ext},\bm F_{\rm info})_{\rm ss}&=-2k\,k_BT,
 \label{eq:SM-linear-covariance}\\
 {\rm Var}(\bm F_{\rm net})_{\rm ss}&=\frac{k_BT}{2k}(c_1-c_2)^2.
 \label{eq:ou-force-moments-explicit}
\end{align}
In particular, Eqs.~\eqref{eq:SM-linear-information-variance}
and~\eqref{eq:SM-linear-covariance} satisfy the correlation -- variance theorem
in Eq.~\eqref{eq:corr-variance-constraint},
SM II. Substitution into the definition of the correlation coefficient gives
\begin{align}
 r_{\rm ss}
 &=\frac{{\rm Cov}(\bm F_{\rm ext},\bm F_{\rm info})_{\rm ss}}
        {\sqrt{{\rm Var}(\bm F_{\rm ext})_{\rm ss}
               {\rm Var}(\bm F_{\rm info})_{\rm ss}}},
 \notag\\
 &=-\sqrt{\frac{2k}{2k+(c_1-c_2)^2/(2k)}}.
 \label{eq:SM-linear-correlation-explicit}
\end{align}
For stable reciprocal coupling, $c_1=c_2$, the sector variances are matched
and nonzero. Equations~\eqref{eq:ou-force-moments-explicit}
and~\eqref{eq:SM-linear-correlation-explicit} then give
\begin{equation}
 {\rm Var}(\bm F_{\rm net})_{\rm ss}=0, \qquad r_{\rm ss}=-1.
 \label{eq:SM-linear-reciprocal-cancellation}
\end{equation}
This is the reciprocal zero-fluctuation benchmark discussed in Example II.

\subsection{Current and entropy production}
We now obtain the rms current constraint and cycle-averaged EPR used in
Fig.~\ref{fig:ou-contours} of the main text. For $\omega>0$, the driving period
is
$\tau=2\pi/\omega$, and the cycle average of any periodic quantity $h(t)$ is
\begin{equation*}
 \langle h\rangle_\tau=\frac{1}{\tau}\int_0^\tau h(t)\,dt.
\end{equation*}
In the long-time periodic state, we write the mean solution as
\begin{equation}
 \bm m(t)={\rm Re}\!\left[\bm M e^{i\omega t}\right],
 \label{eq:SM-linear-periodic-mean}
\end{equation}
where $\bm M$ is the complex amplitude of the oscillating mean position.
Substituting Eq.~\eqref{eq:SM-linear-periodic-mean} and the drive in
Eq.~\eqref{eq:SM-linear-drift-drive} into
Eq.~\eqref{eq:SM-linear-mean-equation} gives
\begin{align*}
 (\mu A+i\omega I)\bm M&=\mu\begin{pmatrix}f_0\\0\end{pmatrix} \\
\implies
 \bm M&=\mu(\mu A+i\omega I)^{-1}\begin{pmatrix}f_0\\0\end{pmatrix}.
\end{align*}
Differentiating Eq.~\eqref{eq:SM-linear-periodic-mean}, the mean transport
current is
\begin{equation*}
\begin{aligned}
 \bm v(t)=\dot{\bm m}(t)
 &=-\omega\big[({\rm Re}\,\bm M)\sin(\omega t)\\
 &\hphantom{=-\omega\big[}\quad+({\rm Im}\,\bm M)\cos(\omega t)\big].
\end{aligned}
\end{equation*}
Using $\langle\sin^2(\omega t)\rangle_\tau
=\langle\cos^2(\omega t)\rangle_\tau=1/2$ and
$\langle\sin(\omega t)\cos(\omega t)\rangle_\tau=0$, we obtain
\begin{equation}
\begin{aligned}
 v_{\rm rms}^2
 &:=\left\langle|\dot{\bm m}(t)|^2\right\rangle_\tau\\
 &=\frac{\omega^2}{2}
 \left(|{\rm Re}\,\bm M|^2+|{\rm Im}\,\bm M|^2\right)
 =\frac{\omega^2}{2}\bm M^\dagger\bm M.
\end{aligned}
 \label{eq:SM-linear-rms-current}
\end{equation}
Here $\dagger$ denotes the conjugate transpose. This is the rms magnitude
of the instantaneous ensemble-mean current, including both coordinates.

Substituting Eq.~\eqref{eq:SM-linear-mean-force} into the main-text
identity, Eq.~\eqref{eq:epr-transport-variance}, gives the instantaneous EPR
in the periodic state:
\begin{equation}
 \dot S_i(t)=\frac{|\dot{\bm m}(t)|^2}{\mu T}
 +\frac{\mu}{T}{\rm Var}(\bm F_{\rm net})_{\rm ss}.
 \label{eq:SM-linear-instantaneous-epr}
\end{equation}
The fluctuation term is phase independent by
Eq.~\eqref{eq:ou-force-moments-explicit}. Therefore, averaging
Eq.~\eqref{eq:SM-linear-instantaneous-epr} over a cycle and using
Eq.~\eqref{eq:SM-linear-rms-current} yields
\begin{equation}
 \langle\dot S_i\rangle_\tau=\frac{v_{\rm rms}^2}{\mu T}
 +\frac{\mu}{T}{\rm Var}(\bm F_{\rm net})_{\rm ss}.
 \label{eq:SM-linear-cycle-epr}
\end{equation}

For prescribed current $v_{\rm rms}=v_0$, the first contribution is fixed.
Minimum entropy production is therefore obtained by solving
\begin{equation*}
\begin{aligned}
 &\min_{c_1,c_2}\ {\rm Var}(\bm F_{\rm net})_{\rm ss}(c_1,c_2),\\
 &\text{subject to}\quad v_{\rm rms}(c_1,c_2)=v_0,\\
 &\hphantom{\text{subject to}\quad} k^2-c_1c_2>0.
\end{aligned}
\end{equation*}
By Eq.~\eqref{eq:ou-force-moments-explicit}, this amounts to minimizing
$(c_1-c_2)^2$ along the stable fixed-current contour, with $k$, $f_0$,
$\omega$, $\mu$, and $T$ fixed. When such a contour intersects the stable
reciprocal manifold, Eq.~\eqref{eq:SM-linear-reciprocal-cancellation}
gives zero fluctuation cost, and Eq.~\eqref{eq:SM-linear-cycle-epr}
reaches the transport floor $v_0^2/(\mu T)$.

To generate Fig.~\ref{fig:ou-contours} in the main text numerically, we fix
$k=2$, $f_0=1.2$, $\omega=1.1$, $\mu=1$, and $k_BT=1$,
and scan $c_1,c_2\in[-3,3]$ on a $1001\times1001$ grid.
From this grid, we extract the connected fixed current contour
branches. On each branch, the sampled point with the smallest 
variance provides the initial guess for refinement using constrained
sequential least-squares programming (SLSQP).
Only $(c_1,c_2)$ are optimized, enforcing $v_{\rm rms}^2=v_0^2$ and
the numerical stability margin $k^2-c_1c_2>10^{-6}$ within the scanned bounds;
the resulting branch minima are compared at each prescribed current.
The optimized correlation in Fig.~\ref{fig:ou-contours}(b) is obtained by
evaluating Eq.~\eqref{eq:SM-linear-correlation-explicit} at the selected
optimum. The geometric waste reduction plotted alongside it is
\begin{equation*}
 \mathcal G_{\rm waste}
 :=1-\frac{{\rm Var}(\bm F_{\rm net})_{\rm ss}^{\min}}
 {{\rm Var}(\bm F_{\rm net})_{\rm ss}^{\max}},
\end{equation*}
where both extrema refer to the same prescribed rms current within the
scanned stable domain, and the denominator is positive. The minimum is
obtained from the constrained refinement, while the maximum is estimated
from sampled points along the same fixed current contour.%
\makeatletter
\@booleantrue\raggedcolumn@sw
\makeatother
\vadjust{\nobreak\vbox to0pt{%
\vskip\baselineskip
\hbox to\columnwidth{\hss\rule{\textwidth}{0.8pt}}\vss}}\par

\end{document}